\documentclass[11pt]{article}
\usepackage{amssymb,amsmath,mathrsfs,enumerate}
\usepackage{graphicx,rotate,multicol}
\usepackage{float}
\usepackage{tocloft}
\usepackage{subfig}
\usepackage[margin=10pt,labelfont=bf]{caption}
\usepackage{cite}
\usepackage{soul}
\usepackage[colorlinks=true,
linkcolor=blue,
urlcolor=blue,
citecolor=red]{hyperref}
\usepackage{multirow}
\usepackage[table]{xcolor}

\makeatletter
\let\Hy@linktoc\Hy@linktoc@page
\makeatother

\usepackage{color}
\definecolor{ourcolor}{rgb}{0.7, 0.25, 0.05}

\let\hat=\widehat
\let\bar=\overline

\def \order(#1){{\mathcal O} \left(#1 \right)}

\def\l {\lambda}

\def\bar {\overline}
\def\be {\begin{equation}}
	\def\ee {\end{equation}}
\def\beq {\begin{equation}}
	\def\eeq {\end{equation}}
\def\bea {\begin{eqnarray}}
	\def\eea {\end{eqnarray}}
\newcommand{\besub}{\begin{subequations}}
\newcommand{\eesub}{\end{subequations}}

\evensidemargin=\oddsidemargin
\allowdisplaybreaks

\title{\bf Radiatively corrected inflation in minimal \(U(1)_{B-L}\): ACT constraints and reheating}

\author {Nabarun Chakrabarty\footnote{nabarun.chakrabarty@visva-bharati.ac.in} \\
	\small\em Department of Physics, Siksha Bhavana, Visva-Bharati, Santiniketan, West Bengal 731235, India
}

\date{}

\begin{document}
	
\maketitle	

\begin{abstract} 
Data from the Atacama Cosmological Telescope (ACT) and DESI on baryon acoustic oscillations reveals that the scalar spectral index $n_s$ is somewhat higher than the value reported by Planck 2018. This has cornered the single-field Starobinsly inflationary setup. In this work, we revisit the role of radiative corrections in explaining the ACT data in the minimal $U(1)_{B-L}$ model. A non-minimal coupling with gravity is assumed.
Incorporating one-loop quantum corrections and renormalisation-group evolution, the parameter space compatible
with the cosmological data is confronted with other experiments. Our findings indicate that ACT-compatible regions can accommodate the observed relic abundance while satisfying direct-detection and collider constraints. We further investigate the post-inflationary dynamics by solving the coupled Boltzmann equations for the inflaton and radiation energy densities for some representative benchmarks. Depending on the inflaton decay width: reheating can occur either after or before the onset of the matter-like oscillatory phase. For the benchmark scenarios considered, the resulting inflationary predictions yield $N_e\simeq 55$ and $7\times10^{-3}\lesssim r\lesssim10^{-2}$, with the scalar spectral index compatible with ACT at $1\sigma$.
\end{abstract} 


\newpage

\hrule \hrule
\tableofcontents
\vskip 10pt
\hrule \hrule


\section{Introduction}
\label{intro}

\section{Introduction}

Inflation provides a compelling framework for describing the early
evolution of the Universe and explaining the origin of primordial
cosmological perturbations. The nearly scale-invariant spectrum of
curvature perturbations predicted by inflation is in excellent
agreement with observations of the cosmic microwave background
(CMB). In particular, the scalar spectral index $n_s$ and the
tensor-to-scalar ratio $r$ provide powerful discriminants among
different inflationary scenarios. The Planck 2018 results have
placed stringent constraints on these observables, significantly
restricting the viable parameter space of several inflationary
models \cite{Planck2020}. Recent measurements from the Atacama
Cosmology Telescope (ACT), particularly its sixth data release,
have further sharpened these constraints and motivated renewed
scrutiny of conventional inflationary predictions
\cite{Louis2025ACTDR6,Calabrese2025ACTExtended}. The inclusion
of baryon acoustic oscillation (BAO) measurements from DESI
provides additional leverage on the cosmological parameter space
\cite{Adame2025DESI,Adame2025DESIVI}. In particular, the
ACT-based analyses favour a scalar spectral index somewhat higher
than the value inferred from the Planck-only analysis, bringing
renewed attention to inflationary potentials that can accommodate
such a shift.

The possibility that quantum corrections can play a significant
role in determining inflationary predictions has consequently
received considerable attention. Radiative corrections modify
the shape of the inflaton potential and can lead to observable
changes in $n_s$ and $r$, even when the underlying tree-level
potential belongs to a familiar class. The role of quantum
effects in non-minimally coupled Higgs inflation was studied in
detail in the context of renormalisation-group evolution and the
effective gravitational coupling
\cite{Barvinsky2009AsymptoticFreedom}. More recently, several
studies have investigated radiatively corrected or quantum-corrected
inflationary scenarios in light of the ACT observations, including
Higgs-like inflation, pole inflation, $\phi^4$ inflation and
Starobinsky-type models
\cite{Gialamas2025ACTRadiativeCorrections,
Wolf2026InflationaryAttractors,
Han2026HiggsPoleInflation,
Yuennan2025QuantumPhi4,
Ahmed2025RadiativeStarobinsky,
Yuennan2025RadiativeCorrectedHiggsInflation}.
Related investigations have explored radiative corrections in
hybrid and other inflationary potentials
\cite{Ahmed2026PolynomialHybrid,
Ahmed2026RadiativeHybridML,
Afshar2026RadiativeInflationSwampland}.
These developments motivate examining radiative corrections in
inflationary models that are directly connected to particle
physics, where the quantum contributions are determined by the
interactions of the underlying theory rather than being introduced
through phenomenological deformations of the inflationary
potential.

Gauge extensions of the Standard Model provide a natural setting
for such an investigation. Among them, the minimal gauged
$U(1)_{B-L}$ framework is particularly well motivated: the
inclusion of three right-handed neutrinos (RHNs) renders the
theory free from gauge and gravitational anomalies and allows
for the generation of light neutrino masses following spontaneous
symmetry breaking. The model also contains a complex scalar
responsible for $B-L$ symmetry breaking and an associated massive
gauge boson, $Z_{B-L}$. The scalar sector provides a portal
between the Standard Model and the new gauge sector, while the
lightest RHN can serve as a dark matter (DM) candidate if
stabilised by an additional discrete symmetry. The phenomenology
of Higgs-portal and RHN DM in the minimal gauged $U(1)_{B-L}$
model has been investigated extensively
\cite{Okada2010HiggsPortalBL,Kaneta2017RHNDarkMatter}.
In particular, the interplay between inflation, DM production
and leptogenesis in this framework has also been explored
\cite{Borah2021MinimalBLInflation}. The new gauge boson and
scalar degrees of freedom are subject to collider and precision
constraints, which further restrict the viable parameter space
\cite{Klasen2017NLO}.

An appealing possibility is to identify the scalar responsible
for $B-L$ symmetry breaking as the inflaton by introducing a
non-minimal coupling to gravity. In this way, the inflationary
sector is not independent of the particle-physics model: the
same scalar, gauge and Yukawa interactions that determine the
low-energy phenomenology also govern the quantum corrections
to the inflationary potential. The resulting connection makes
the inflationary observables sensitive to the parameters of the
$B-L$ sector. In the present work, we investigate this possibility
by incorporating one-loop corrections to the scalar potential,
the non-minimal gravitational coupling and the inflaton kinetic
term. We further employ renormalisation-group (RG) evolution
to consistently connect the couplings at the $B-L$-breaking
scale to those relevant during inflation. The importance of
such RG-improved treatments in non-minimally coupled inflation
has been established in earlier studies
\cite{Barvinsky2009AsymptoticFreedom,
Enckell2018RunningNonminimalInflation}.
Our analysis is also motivated by recent investigations of
radiative inflation in the light of ACT data
\cite{Gialamas2025ACTRadiativeCorrections,
Yuennan2025RadiativeCorrectedHiggsInflation}.

A consistent assessment of the inflationary predictions also
requires an understanding of the post-inflationary evolution.
At the end of inflation, the inflaton generally does not transfer
all its energy instantaneously into a thermal bath. Instead,
the scalar condensate undergoes coherent oscillations and
gradually loses energy through its interactions with other
fields. Depending on the form of the inflaton potential, the
averaged equation of state during these oscillations can differ
significantly from that of pressureless matter. In particular,
coherent oscillations in a quartic potential lead to radiation-like
evolution, whereas a quadratic potential gives rise to
matter-like behaviour \cite{Turner1983CoherentOscillations}.
The subsequent transfer of energy from the inflaton to
relativistic degrees of freedom determines the reheating history
and the temperature at which radiation domination is established.
The theoretical framework of reheating, including perturbative
decay and non-perturbative particle production, has been developed
in a number of seminal works
\cite{Kofman1994Reheating,
Kofman1997TheoryReheating,
Allahverdi2010Reheating}.

In particular, the reheating temperature $T_{\rm RH}$ need not
coincide with the maximum temperature $T_{\max}$ attained by
the radiation bath during the reheating epoch. The distinction
is important because the thermal history before radiation
domination can influence particle production and the subsequent
evolution of the relic abundance
\cite{Giudice2001LargestTemperature,
Drewes2017OnsetReheating}. Furthermore, the post-inflationary
expansion history affects the relation between the number of
inflationary e-folds and the observable CMB pivot scale. This
dependence has been studied in a model-independent manner
and used to derive constraints on inflationary scenarios
\cite{Martin2014Encyclopaedia,
Dai2014ReheatingConstraints,
Cook2015ReheatingConstraints}. Recent investigations have
also revisited reheating in the context of ACT-compatible
inflationary models
\cite{Zharov2025ReheatingStarobinskyHiggs,
Haque2025ACTReheating,
Chakraborty2025InfraredGravitationalReheating}.
These considerations make it necessary to determine the
post-inflationary expansion history consistently rather than
assuming an instantaneous transition to radiation domination.

In this work, we study radiatively corrected inflation in the
minimal gauged $U(1)_{B-L}$ model, with the $B-L$-breaking
scalar identified as the inflaton and coupled non-minimally to
gravity. Some works on the role of quantum corrections in the ACT context are \cite{Gialamas2025ACTRadiativeCorrections,
Yuennan2025RadiativeCorrectedHiggsInflation,
Wolf2026InflationaryAttractors,Han2026HiggsPoleInflation,
Yuennan2025QuantumPhi4,Ahmed2025RadiativeStarobinsky,
Ahmed2026PolynomialHybrid,Ahmed2026RadiativeHybridML,
Afshar2026RadiativeInflationSwampland,Yuennan2026MarginalStarobinsky}.
We first determine the inflationary parameter space
compatible with the recent ACT constraints on the scalar
spectral index, incorporating one-loop quantum corrections
and RG evolution. The resulting parameter space is subsequently
confronted with low-energy constraints from perturbativity,
vacuum stability, collider searches and DM phenomenology.
In particular, we examine whether the parameter regions
compatible with ACT can simultaneously reproduce the observed
RHN DM relic abundance while satisfying direct-detection bounds.

We then investigate the post-inflationary dynamics by solving
the coupled Boltzmann equations governing the inflaton and
radiation energy densities. An important feature of the scalar
potential in our framework is the possibility of two distinct
oscillatory regimes: an initial radiation-like phase, followed
by a matter-like phase when the quadratic contribution to the
potential becomes relevant. We demonstrate that the relative
ordering of the onset of the matter-like phase and the completion
of reheating depends on the inflaton decay width. In particular,
sufficiently large decay widths can lead to reheating completion
before the matter-like oscillatory regime is reached. We
illustrate both possibilities through representative benchmark
scenarios and determine the corresponding number of inflationary
e-folds by consistently matching the inflationary and
post-inflationary histories.

Our analysis thus establishes a connection between CMB
observables, the low-energy $B-L$ phenomenology and the
post-inflationary thermal history within a single
particle-physics framework. It demonstrates how radiative
corrections, constrained by the interactions of the minimal
$U(1)_{B-L}$ theory, can accommodate the ACT-preferred
inflationary predictions while retaining a viable DM candidate
and a consistent reheating history.

\section{The minimal $U(1)_{B-L}$ setup and its DM phenomenology in a nutshell}\label{model}
We consider the $SU(3)_c \times SU(2)_L \times U(1)_Y \times U(1)_{B-L}$ in this work. The most minimal field content includes a complex scalar $S$ and three right-handed neutrinos $N_{1,2,3}$. A $\mathbb{Z}_2$ symmetry is additionally imposed to stabilise $N_1$ as a DM candidate. The gauge and $\mathbb{Z}_2$ charges of the various fields are shown in Table \ref{tab:BL_fields}.
\begin{table}[h]
\centering
\begin{tabular}{c|c|c|c|c}
\hline
Field & $SU(3)_c$ & $SU(2)_L$ & $U(1)_Y$ & $U(1)_{B-L}$ \\
\hline
$Q_L$  & 3 & 2 & $1/6$ & $1/3$ \\
$u_R$  & 3 & 1 & $2/3$ & $1/3$ \\
$d_R$  & 3 & 1 & $-1/3$ & $1/3$ \\
$L_L$  & 1 & 2 & $-1/2$ & $-1$ \\
$e_R$  & 1 & 1 & $-1$ & $-1$ \\
$N_R$  & 1 & 1 & 0 & $-1$ \\
$H$    & 1 & 2 & $1/2$ & 0 \\
$S$ & 1 & 1 & 0 & $2$ \\
\hline
\end{tabular}
\caption{Field content and gauge quantum numbers of the minimal $U(1)_{B-L}$ model.}
\label{tab:BL_fields}
\end{table}
This particular assignment of the $B-L$ charges eliminates the triangular gauge anomalies. The kinetic terms involving the new fields are
\bea
\mathcal{L}_{\text{KE}} \supset (D_\mu S)^\dagger (D^\mu S) + \sum_{\alpha=1,2,3}\bar{N_\alpha} i \gamma^{\mu} D_\mu P_R N_\alpha,
\eea
where $D_{\mu} = \partial_{\mu} + i q_{BL} g_{BL} (Z_{BL})_\mu$ refers to the covariant derivative. Here, $Z_{BL}$ and $g_{BL}$ respectively denote the gauge field and gauge coupling corresponding to the $B-L$ symmetry and $q_{BL}$ denotes the charge of a given field. Next, we parameterise the scalar multiplets as
\begin{equation}
H =
\begin{pmatrix}
G^+ \\
\dfrac{1}{\sqrt{2}}(v+h_0+iG_0)
\end{pmatrix},
\qquad
S =
\frac{1}{\sqrt{2}}
\left(v_{BL}+s_0+ia_0\right).
\label{e:scalar_mult}
\end{equation}
In Eqn.(\ref{e:scalar_mult}), $v$ and $v_{BL}$ are the vacuum expectation values. The gauge field thus picks up a mass $m_{Z_{BL}} = 2 g_{BL} v_{BL}$ following a spontaneous breaking of $U(1)_{B-L}$. The gauge sector can therefore be described in terms of $m_{Z_{BL}}$ and $g_{BL}$.

The most general tree-level scalar potential consistent with the gauge and $\mathbb{Z}_2$ symmetries then reads
\begin{equation}
V_{\text{tree}}(H,S) =
-\mu_H^2 H^\dagger H
-\mu_S^2 S^\dagger S
+\lambda_H (H^\dagger H)^2
+\lambda_{HS}(H^\dagger H)S^\dagger S
+\lambda_S(S^\dagger S)^2 .
\end{equation}
The scalar potential induces mixing between $H$ and $S$, giving rise to the mass eigenstates $h$ and $s$. The mixing is controlled by an angle $\theta$ through
\begin{equation}
\begin{pmatrix}
h_0\\
s_0
\end{pmatrix}
=
\begin{pmatrix}
\cos\theta & \sin\theta\\
-\sin\theta & \cos\theta
\end{pmatrix}
\begin{pmatrix}
h\\
s
\end{pmatrix}.
\end{equation}
We identify $h$ as the SM-like Higgs and thus set $m_h$ = 125 GeV. The quartic couplings can then be expressed in terms of the masses and mixing-angle as
\besub
\bea
\lambda_H
=
\frac{
m_h^2\cos^2\theta
+
m_s^2\sin^2\theta
}{
2v^2
}, \\
\lambda_{HS}
=
\frac{
\left(m_s^2-m_h^2\right)
\sin\theta\cos\theta
}{
v\,v_{BL}
}, \\
\lambda_S
=
\frac{
m_h^2\sin^2\theta
+
m_s^2\cos^2\theta
}{
2v_{BL}^2
}.
\eea
\eesub
The scalar sector can be parametrised by $\{m_h,m_H,\sin\theta \}$.
Finally, we quote the Yukawa interactions in terms of the RHNs below as
\begin{equation}
-\mathcal{L}_Y
\supset
\sum_{i=1}^{3} \sum_{\alpha = 2,3}
\sum_{\alpha=1,2,3} y_\alpha \bar{N_\alpha^c} N_\alpha S + h_\nu^{i \alpha} \bar{L_{Li}} H N_\alpha  + h.c.
\end{equation}

The first term generates Majorana masses following the spontaneous breaking of $U(1)_{B-L}$. The corresponding Yukawa matrix is chosen diagonal without loss of generality. One therefore obtains $m_{N_\alpha} = \sqrt{2} y_\alpha v_{BL}$. The second term describes the Dirac Yukawa interactions involving $N_{2,3}$, thereby generating masses for the light neutrinos. We do not discuss neutrino masses any further in this study and therefore identify the relevant fermionic parameters as $\{m_{N_1},m_{N_2},m_{N_3}\}$.

The lightest right-handed neutrino $N_1$ serves as a viable dark
matter (DM) candidate owing to the imposed $\mathbb{Z}_2$ symmetry. 
The relic abundance is generated by $N_1 \bar{N_1}$ annihilations to particles in the thermal bath \footnote{Reviews on WIMP DM are \cite{Queiroz2017WIMPReview,Roszkowski2018WIMP,Arcadi2025WaningWIMP}}. The annihilation channels receive contributions from $s$-channel scalar and $Z_{BL}$ exchange, as well as from $t$-channel processes \cite{Okada2010HiggsPortalBL,Kaneta2017RHNDarkMatter}. In
particular, resonant annihilation near \(2m_{N_1}\simeq m_{Z_{BL}}\)
or \(2m_{N_1}\simeq m_s\) can significantly enhance the annihilation
rate and play an important role in reproducing the observed DM relic
abundance.

Given the Majorana nature of $N_1$, it couples axially to $Z_{BL}$ while the quarks couple to $Z_{BL}$ vectorially. Therefore, the $Z_{BL}$-mediated amplitude to DM-nucleon scattering is velocity suppressed in the non-relativistic limit appropriate to direct detection experiments. The dominant contribution comes from the $h$- and $s$-mediated amplitudes. More details and important formulae for $N_1$-nucleon scattering in an $U(1)_{B-L}$ setup can be found in \cite{Okada2010HiggsPortalBL,Kaneta2017RHNDarkMatter,
Ellis2000ElasticScattering} and are therefore skipped here for brevity.

\section{Radiatively corrected inflation in the minimal $U(1)_{B-L}$ and ACT data}

\subsection{Inflationary framework}

In this subsection, we discuss inflation following the formalism in \cite{Barvinsky2009AsymptoticFreedom,Yuennan2025RadiativeCorrectedHiggsInflation,Barvinsky2008,DeSimone2009,Barvinsky2012,Bezrukov2011,Steinwachs2011,Steinwachs2013,Bezrukov2013}. Also, a recent study for the SM Higgs is \cite{Yuennan2025RadiativeCorrectedHiggsInflation}. The relevant action in the Jordan frame reads
\bea
S = \int d^4x \sqrt{-g} \left[(1 + \xi_H H^\dagger H + \xi_S S^\dagger S)R  - V_{\text{tree}}(H,S)\right] \label{e:SJ}
\eea 
In Eqn.(\ref{e:SJ}), $\xi_H$ and $\xi_S$ are non-minimal couplings parameterising the interactions of the corresponding scalar multiplets with gravity. The inflaton in this study is identified as the background field 
$\phi$ along the CP-even component of $S$, i.e. $s \simeq \phi$. After incorporating quantum corrections to the kinetic term, scalar potential, and matter-gravity couplings, the effective action can be written as
\begin{equation}
S \supset \int d^4x \sqrt{-g}
\left[
U(\phi)R
-\frac{1}{2}G(\phi)\partial_\mu\phi\partial^\mu\phi
-V(\phi)
\right]. \label{e:SJ}
\end{equation}
The functions $U(\phi),V(\phi)$ and $G(\phi)$ encapsulate one-loop radiative corrections as detailed below.
\besub
\bea
V(\phi) &=& V_0(\phi) + V_{1-\text{loop}}(\phi), \\
&\simeq& -\frac{1}{2}\mu_S^2\phi^2
+\frac{\lambda_S}{4}\phi^4 + \frac{\lambda_S}{64\pi^2}
A\phi^4\ln\left(\frac{\phi}{\mu}\right).
\eea
\eesub
The second term arises from the Coleman--Weinberg correction to the tree-level potential, with the radiative effects encoded in the coefficient $A$. Here, $\mu$ denotes the dimensional-regularisation scale.
For the minimal $U(1)_{B-L}$ setup, one finds
\begin{equation}
A
=
\frac{
20\lambda_S^2
+2\lambda_{HS}^2
+96g_{BL}^4
-\sum_{\alpha=1,2,3} y_\alpha^4
}{
\lambda_S
} \label{e:A}.
\end{equation}

Next, the function $U(\phi)$ can be split into tree-level and a 1-loop components as
\besub
\bea
U(\phi) &=& U_0(\phi) + U_{1-\text{loop}}(\phi), \\
&\simeq&
\frac{1}{2}\left(M_P^2+\xi_S\phi^2\right)
+\frac{1}{16\pi^2}
C\phi^2\ln\left(\frac{\phi}{\mu}
\right).
\eea
\eesub
In the above, $\xi_S \gg 1$ is the non-minimal coupling parameterising the strength of the $\phi R^2$ interaction. The dominant quantum effect to the coefficient $C$ comes from the Goldstone mode $a_0$ and reads  
\begin{equation}
C=\l_S \xi_S+\mathcal{O}\!\left(\xi_S^0\right).
\end{equation}
The choice of a large $\xi_S$ is justified later in the section.
Finally, $G(\phi)$ captures field-renormalisation of the inflaton through
\begin{equation}
G(\phi)
\simeq
1+\frac{1}{16\pi^2}
D\ln\left(\frac{\phi}{\mu}\right),
\end{equation}
where
\begin{equation}
D  = \sum_{\alpha = 1,2,3}y^2_\alpha - 6 g^2_{BL}.
\end{equation}
Since the canonical Einstein-Hilbert term is not recovered from the Jordan frame action, one transforms to the Einstein frame through a Weyl transformation of the form
\begin{equation}
\hat{g}_{\mu\nu}
=
\frac{2U(\phi)}{M_P^2}g_{\mu\nu}.
\end{equation}
The "hat" denotes quantities in the Einstein frame in this study. The inflaton potential in the Einstein frame then looks like
\be
\hat{V}(\hat{\phi}) = \Big(\frac{M_P^2}{2}\Big)^2~\frac{V(\phi)}{U^2(\phi)}
= \frac{V(\phi)}{\Big(1 + \xi_S \frac{\phi^2}{M_P^2}\Big)^2}
\ee
with the canonically normalized inflaton satisfying
\begin{equation}
\left(
\frac{d\hat{\phi}}{d\phi}
\right)^2
=
\frac{M_P^2}{2}
\left[
\frac{G U+3(U')^2}{U^2}
\right].
\end{equation}
A renormalisation group (RG)-improved treatment is adopted in line with the discussion in [2009]. Therefore
\besub
\bea
V(\phi) \rightarrow V_{\text{RG}}(\phi) &=& -\frac{1}{2}\mu_S^2(t)G(t)\phi^2
+\frac{\lambda_S(t)}{4}G^2(t)\phi^4 + \frac{\lambda_S(t)}{64\pi^2}
A(t)G^2(t)\phi^4\ln\left(\frac{\phi}{\mu}\right), \\
U(\phi) \rightarrow U_{\text{RG}}(\phi) &=& \frac{1}{2}\left(M_P^2+\xi_S(t)G(t)\phi^2\right)
+\frac{1}{16\pi^2}
C(t)G(t)\phi^2\ln\left(\frac{\phi}{\mu}
\right),
\eea
\eesub
where $t = \ln\Big( \frac{\phi}{\mu} \Big)$. The inflationary evolution proceeds from $\phi_{\text{ini}}$ to $\phi_{\text{end}}$ (correspondingly, from $t_{\text{ini}}$ to $t_{\text{end}}$). For approximately 50--60 e-folds, this interval is much shorter than the RG-evolution interval from the $B-L$-breaking scale $v_{BL}$ to $\phi_{\text{ini}} \sim \frac{M_P}{\sqrt{\xi_S}}$. This permits an approximation where the solutions of the RG equations are considered only up to terms linear in $\Delta t = t - t_{\text{end}}$ \cite{Barvinsky2009AsymptoticFreedom}. The RG-improved potential in the Einstein frame then reads
\besub
\bea
\hat{V}_{\text{RG}}(\hat{\phi}) = \frac{V_{\text{RG}}(\phi)}{\Big(1 + \xi_S(t_{\text{end}}) G(t_{\text{end}})\frac{\phi^2}{M_P^2}\Big)^2}
\eea
\eesub
In the large-field $\phi \gtrsim M_P/\sqrt{\xi_S}$ regime, one further approximates
\besub
\bea
 \hat{V}_{\text{RG}}(\hat{\phi}) &\simeq& M_P^4  \frac{\l_S(t_{\text{end}})}{4\xi_S(t_{\text{end}})^2} \bigg[ 1 - \frac{2 M^2_P}{\xi_S(t_{\text{end}})} + \frac{A_I(t_{\text{end}})}{16 \pi^2}\ln\Big( \frac{\phi}{\phi_{\text{end}}} \Big) \bigg], \label{e:v_inf} \\
\text{where}~ A_I(t) &=& A(t) - \frac{4 C(t)}{\xi_S(t)} = A(t) - 4 \l_S(t). \label{e:AI} 
\eea 
\eesub
Eqns.(\ref{e:v_inf}) and (\ref{e:AI}) imply that the couplings entering the Einstein frame inflationary potential are to be computed at the RG scale $\phi_{\text{end}}$. In the context of RG equations, we make an important remark. In the presence of the non-minimal gravitational coupling
\begin{equation}
    \mathcal{L} \supset -\xi_S S^\dagger S R,
\end{equation}
the Weyl transformation to the Einstein frame induces a
non-canonical kinetic term for the real component of the
complex scalar field $S=s_0+i a_0$. Consequently, the propagator of $s_0$ is modified by the factor
\begin{equation}
   f
    =
    \frac{1+\xi_S \phi^2/M_P^2}
    {1+(1+6\xi_S)\xi_S \phi^2/M_P^2},
\end{equation}
Thus, while calculating the one-loop $\beta$-functions, one makes the replacement $\frac{i}{p^2 - m^2}\longrightarrow
    f\frac{i}{p^2 - m^2}$ for the $s_0$ propagator while keeping the $a_0$ propagator unchanged. This formalism is elaborated in [2009] for the SM Higgs inflaton and we adopt the same technique for an inflaton coming from $S$. We refer to [2009] for more details. The factor is very close to unity for $\phi \ll M_P/\sqrt{\xi_S}$ implying that the $\beta$-functions derived through this formalism coincide with the standard expressions in the small field regime. However, $f$ approaches the value $\frac{1}{6 \xi_S}$ around the inflation scale $\gtrsim M_P/\sqrt{\xi_S}$ thereby effectively decoupling the contribution from $s_0$ in the $\beta$-functions.

We are now in a position to compute the slow-roll parameters in terms of the canonically normalized Einstein-frame field 
$\hat{\phi}$. That is,
\besub
\bea
\hat{\epsilon}
&=&
\frac{M_P^2}{2}
\left(
\frac{1}{\hat{V}_{\text{RG}}}
\frac{d\hat{V}_{\text{RG}}}{d\hat{\phi}}
\right)^2 \simeq 
\frac{4}{3} \left( \frac{M_P^2}{\xi_S \phi^2} + \frac{A_I}{64 \pi^2} \right)^2, \\
\hat{\eta} &=& M_P^2
\frac{1}{\hat{V}_{\text{RG}}}
\frac{d^2\hat{V}_{\text{RG}}}{d\hat{\phi}^2} \simeq -\frac{4 M^2_P}{3\xi_S \phi^2}.
\eea
\eesub
We have taken $|A_I| \ll 64\pi^2$ in the above in line with the perturbative nature of the quantum corrections.
The slow-roll parameters are to evaluated at the horizon-exit scale 
$\phi=\phi_{\text{ini}}$. Inflation ends at $\phi_{\text{end}}$ when
$\hat{\epsilon} =1$ and one subsequently obtains $\phi_{\text{end}} = (4/3)^{1/4}M_P/\sqrt{\xi_S}$. The number for e-foldings for the $\phi_{\text{ini}} \to \phi_{\text{end}}$ stage can be calculated as 
\be
N_e = 3\int_{\phi_{\text{ini}}}^{\phi_{\text{end}}}d\phi~\frac{H^2(\phi)}{F(\phi)} \simeq \frac{48 \pi^2}{A_I}\ln\left(1+\frac{\phi_{\text{ini}}^2}{\phi^2_I} \right), \label{e:Ne_phi_1}
\ee
where $\phi_I = \frac{8\pi M_P}{\sqrt{A_I \xi_S}}$. Eqn.(\ref{e:Ne_phi_1}) therefore connects the horizon-exit scale $\phi_{\text{ini}}$ to the number of inflationary e-folds $N_e$. More details about the calculation are given in the Appendix. Inverting the above leads to 
\be
\phi_{\text{ini}} =  (e^x - 1)^{1/2}\phi_I \label{e:Ne_phi_2}
\ee
with $x = \frac{N_e A_I}{48\pi^2}$. The spectral index of the curvature perturbation is given by
\bea
n_s = 1 - 6 \hat{\epsilon} + 2 \hat{\eta}
\simeq 1 - \frac{2}{N_e}\left(\frac{x}{e^x - 1}\right) - \frac{9}{2 N_e^2}  \bigg(\frac{xe^x}{e^x - 1}\bigg)^2. \label{e:ns} 
\eea
Similarly, the scalar-to-tensor ratio reads
\bea
r = 16\hat{\epsilon} \simeq \frac{12}{N^2_e}\bigg(\frac{xe^x}{e^x - 1}\bigg)^2. \label{e:r}
\eea
The quantities $n_s$ and $r$ are to be evaluated at $\phi_{\text{ini}}$.
We have used Eqns.(\ref{e:Ne_phi_1}) and (\ref{e:Ne_phi_2}) while expressing these quantities as functions of $N_e$. The key observation is that radiative corrections entering through the coefficient $A_I$ dictate the values of these CMB observables. In this connection, the main restriction on the size of $\xi_S$ comes from the power spectrum of the scalar metric perturbation $A_s$. That is
\be
A_s = \frac{\hat{V}}{24 \pi^2 M^4_P \hat{\epsilon}} \simeq \frac{N_e^2}{72\pi^2}\frac{\l_S(\phi_{\text{end}})}{\xi_S^2} \left( \frac{e^x - 1}{x e^x} \right)^2. \label{e:As}
\ee
An observed value $\simeq 2.2 \times 10^{-9}$ for $A_s$ accordingly implies
$\frac{\l_S(\phi_{\text{end}})}{\xi_S^2} \sim 4.2 \times 10^{-10}\left( \frac{x e^x}{e^x - 1} \right)^2$. This naturally translates to $\xi_S \gg 1$ for a conservative $\l_S \lesssim 1$ at the horizon-exit epoch. 

\subsection{Compatibility with ACT data}

\begin{figure}[htpb!]{\centering
\includegraphics[height = 7 cm, width = 8 cm]{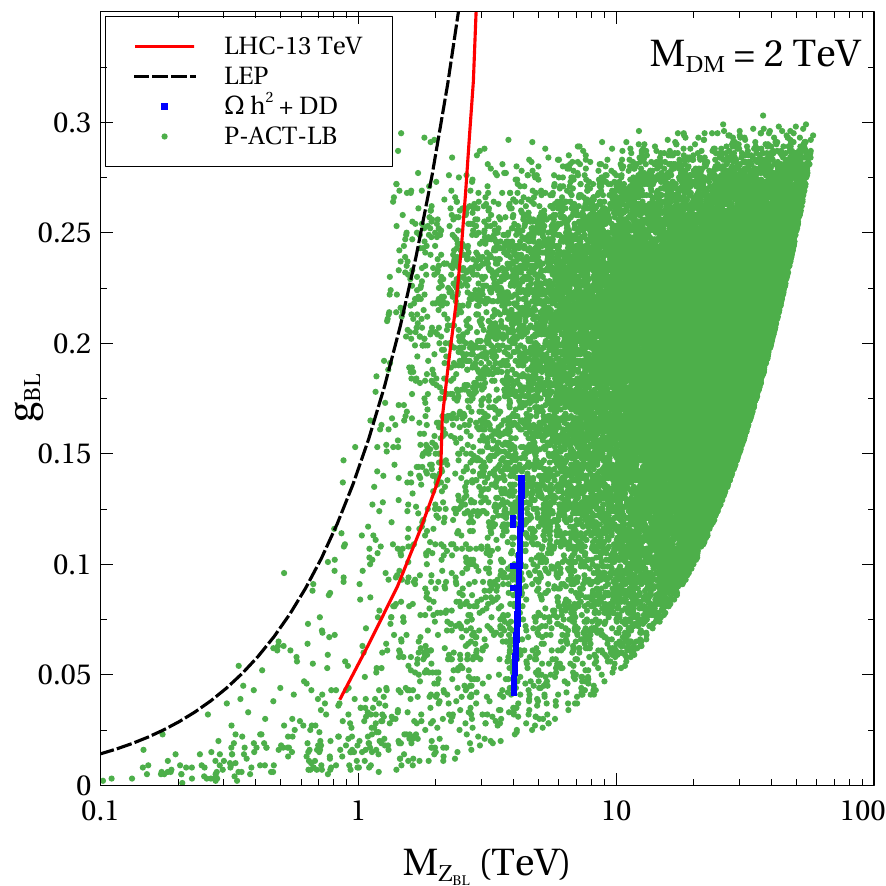}~~
\includegraphics[height = 7 cm, width = 8 cm]{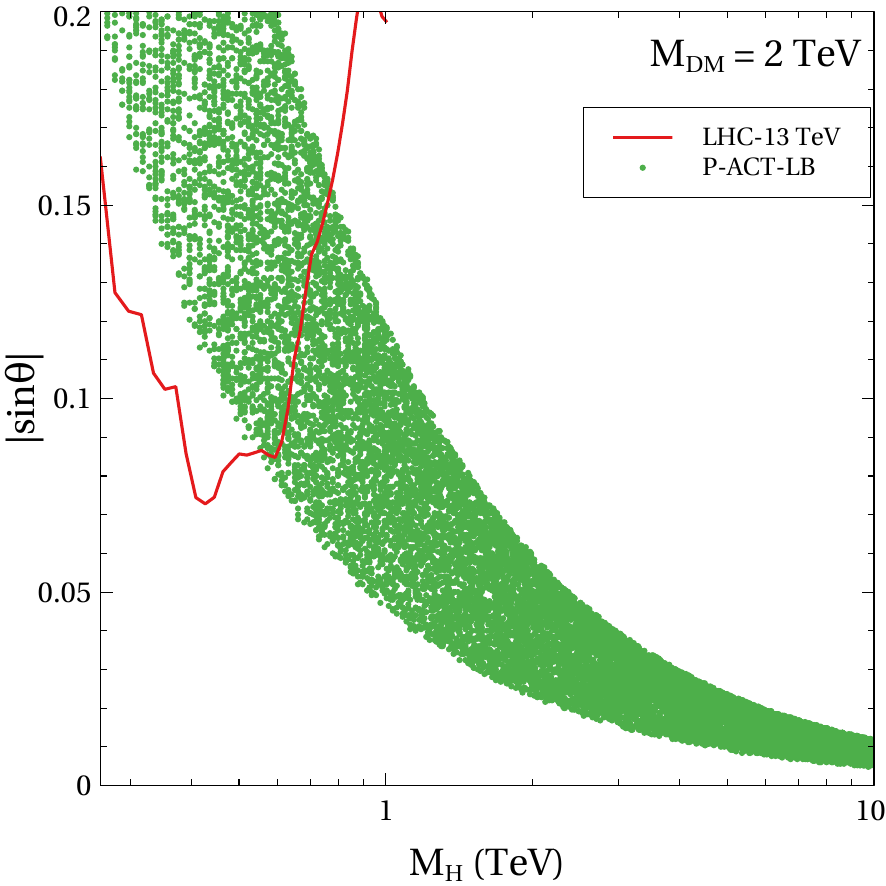}}
\caption{ACT-compatible parameter points in the $m_{Z_{BL}}-g_{BL}$ plane (left) and $m_H-\sin\theta$ plane (right) for $m_{\text{DM}}$ = 2 TeV. The $m_{Z_{BL}}-g_{BL}$ plane also shows parameters leading to the observed $\Omega h^2$ and direct detection rates below the latest LZ bound. Exclusion limits from LEP and LHC are shown using dotted and solid lines respectively. While, the region to the left of the exclusion lines are disallowed in the left plane, the region above the exclusion line is disallowed in the right plane. 
The color-coding is explained in the legends.}
\label{f:2tev}
\end{figure}

\begin{figure}[htpb!]{\centering
\includegraphics[height = 7 cm, width = 8 cm]{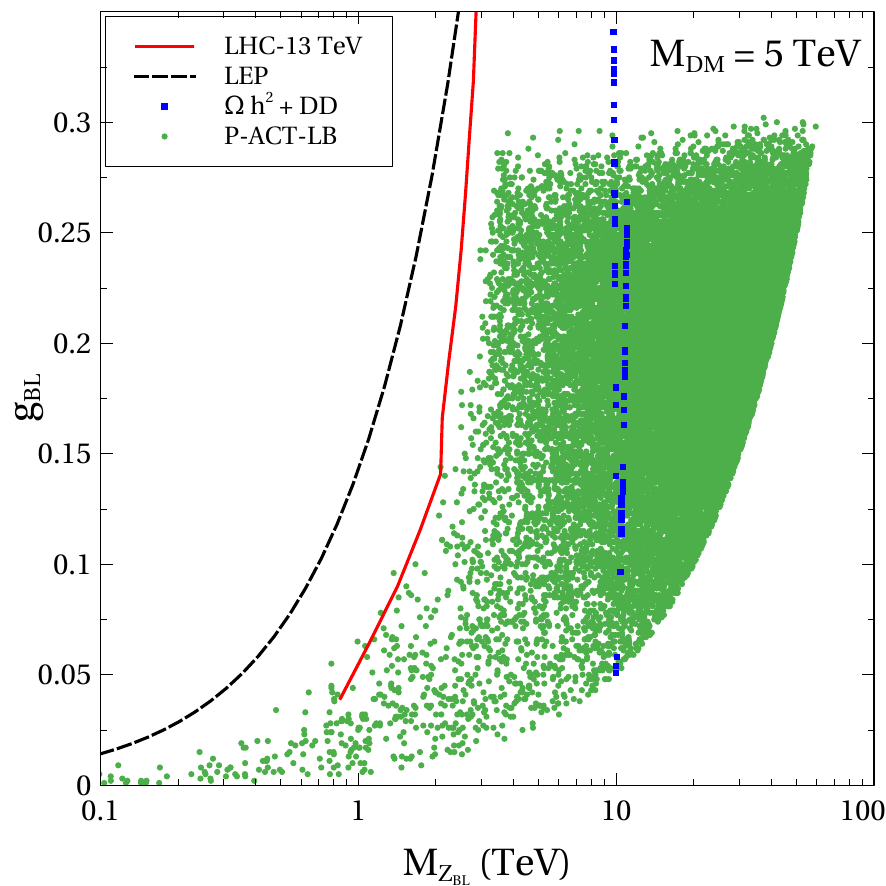}~~
\includegraphics[height = 7 cm, width = 8 cm]{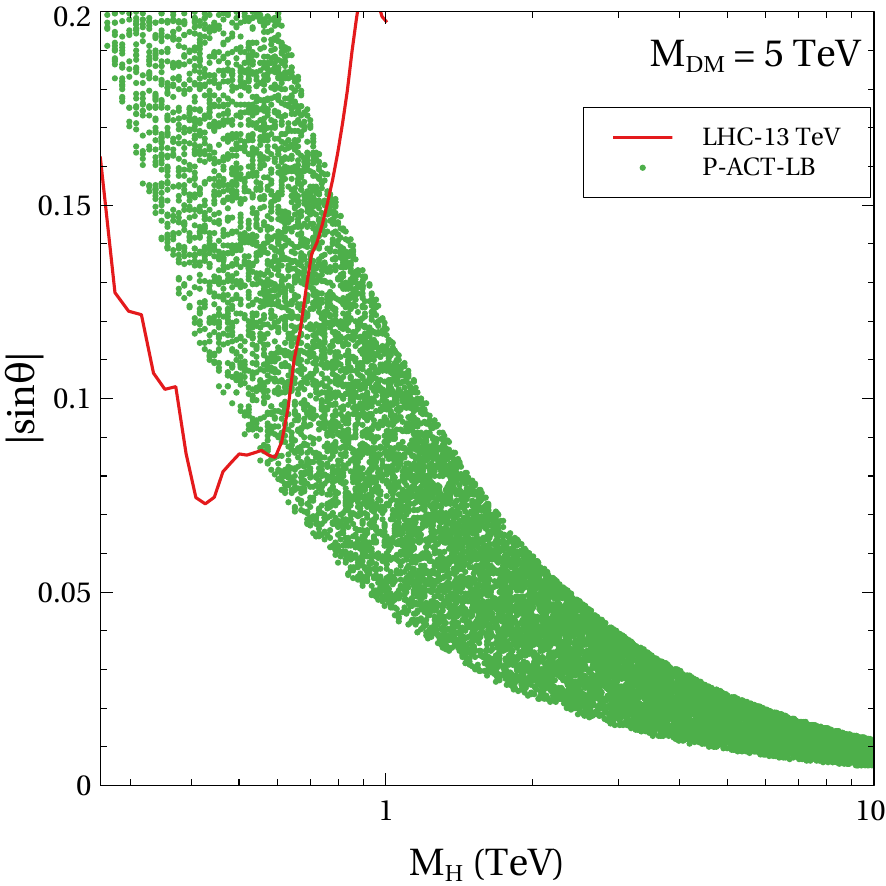}}
\caption{Same as Fig.\ref{f:2tev} but for $m_{DM}$ = 5 TeV.}
\label{f:5tev}
\end{figure}

\begin{figure}[htpb!]{\centering
\includegraphics[height = 7 cm, width = 8 cm]{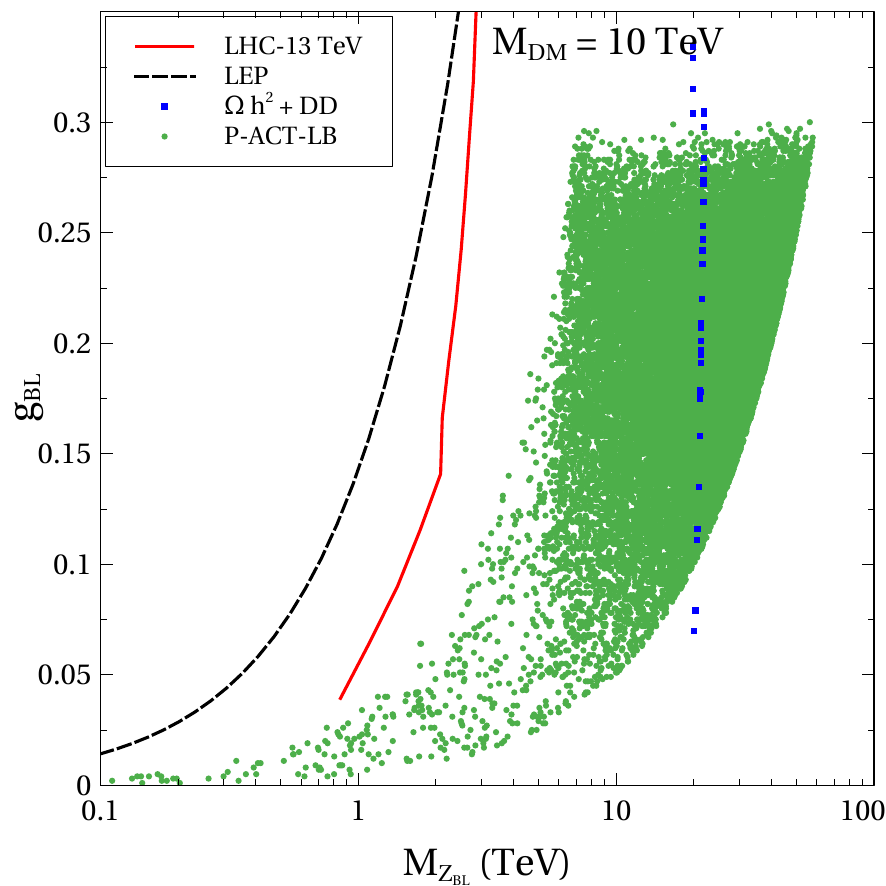}~~
\includegraphics[height = 7 cm, width = 8 cm]{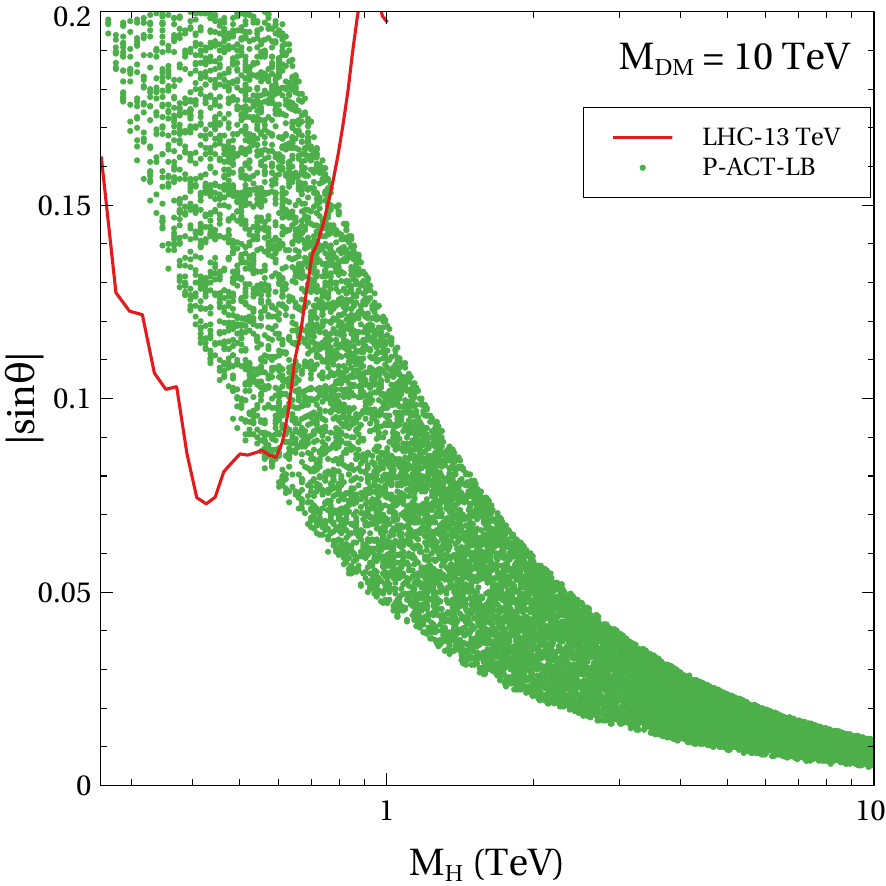}}
\caption{Same as Fig.\ref{f:2tev} but for $m_{DM}$ = 10 TeV.}
\label{f:10tev}
\end{figure}

The radiative inflation machinery in the minimal $U(1)_{B-L}$ is
confronted with the ACT measurement of the scalar spectral index $n_s$ in this subsection. Firstly, we choose our input energy scale to be $\phi = m_t$. The model parameter space is described in terms of the set $\{m_{Z_{BL}},m_h,m_H,m_{N_1},m_{N_2},m_{N_3}, g_{BL}, \sin\theta, \xi_S(m_t) \}$ and hence one can compute the model couplings at the input scale using the various formulae in Section \ref{model}. Our analysis proceeds as follows.
\begin{itemize}
\item We vary the model parameters in the following ranges
\besub
\bea
100~\text{GeV} < m_{Z_{BL}},m_H,m_{N_1},m_{N_2} < 10~\text{TeV},\\
10^{-4} < g_{BL},|\sin\theta| < 1,~100 < \xi_S(m_t) < 20000.
\eea
\eesub
We consider three illustrative DM-mass benchmarks: $m_{N_1}=2$, 5, and 10 TeV.
The number of $e$-folds, $N_e$, is not fixed by the measured value of
$n_s$ alone: its precise value also depends on the post-inflationary
expansion history, including reheating. We therefore treat $N_e$ as a
scan parameter over $50<N_e<60$, rather than picking a single value
at this stage.
Only those parameter points are retained that successfully pass the following perturbativity and bounded-from-below constraints
\besub
\bea
|\l_i|,~|y_\alpha|,~|g_{BL}| < 1, \\
\l_1 > 0,~\l_2 > 0,~4\l_1 \l_2 - \l_3^2 > 0.
\eea
\eesub
We emphasize that the perturbativity bounds adopted in this study are more stringent than the more commonly taken limit of $\sqrt{4\pi}$ or $4\pi$. This is aimed to ensure $|A_I| \ll 64\pi^2$ discussed in the previous section.  

\item The allowed parameter points are evolved from the input scale to the inflationary scale that we approximate to be
\be
\phi_{\text{end}} \simeq \left(\frac{4}{3}\right)^{1/4}
  \frac{M_P}{\sqrt{\xi_S(m_t)}}.\label{e:phiend_appr}
\ee
We note the typically slow RG running of non-minimal couplings allows us to approximate $\xi_S(\phi_\text{end}) \simeq \xi_S(m_t)$ in Eqn.(\ref{e:phiend_appr}).

\item Points that violate perturbativity or bounded-from-belowness at any point in course of RG evolution are discarded. The coefficient $A_I(t_{\text{end}})$, and subsequently $n_s$ and $r$ are evaluated using the input value of $N_e$.

\item Only those paramater points are finally retained that lead to the spectral index $n_s$ within the ACT $2\sigma$ range, i.e., $0.9675 < n_s < 0.9811$. Therefore, this RG-driven analysis clearly connects inflationary observables to the low energy parameter space.

\end{itemize}
The surviving  points are shown in the
$m_{Z_{BL}}$--$g_{BL}$ and $m_H$--$\sin\theta$ planes in Figs.\ref{f:2tev}, \ref{f:5tev} and \ref{f:10tev} for $m_{N_1}$ = 2 TeV, 5 TeV and 10 TeV respectively. Parameter points that lead to $0.10 \leq \Omega h^2 < 0.12$ and direct detection rates below the latest LUX-ZEPPELIN (LZ) bound \cite{Aalbers2025LZ} are independently projected into the corresponding $m_{Z_{BL}}$--$g_{BL}$ planes. Exclusion bounds from colliders stemming from non-observation of a $Z^\prime$ are also shown \cite{Klasen2017NLO}.
These plots
provide complementary views of the same viable parameter set: the
first displays the allowed gauge-sector parameters, while the second
shows the constraints on the additional scalar and its mixing with the
SM Higgs.

The left panels of Figs.\ref{f:2tev},\ref{f:5tev} and \ref{f:10tev} show that
upper bounds $m_{Z_{BL}} \lesssim 70$ TeV and $g_{BL} \lesssim 0.3$ are obtained by requiring that the $n_s$ computed using couplings at 
$\phi_{\text{end}}$ is consistent with ACT at $2\sigma$. Such stringent upper bounds are an important finding of this study that cannot be obtained from low energy observables alone. In addition, the ACT-compatible parameter regions become narrower with an increase in DM mass. Consequently, while some parameter points are excluded by the LHC 13 TeV data for $m_{N_1}$ = 2 TeV, nearly the entire ACT-compatible region remains unaffected by the same for $m_{N_1}$ = 10 TeV. On the DM part, the points satisfying
$0.10<\Omega h^2<0.12$ occur only in the vicinity of the
$Z_{BL}$ pole, i.e., $2m_{N_1}\simeq m_{Z_{BL}}$. Consequently, the relic-density requirement selects a narrow resonant
corridor rather than a broad region of the
$m_{Z_{BL}}$--$g_{BL}$ plane. The location of this corridor moves to
larger $m_{Z_{BL}}$ as the DM mass is increased. Importantly, the DM-compatible blue points overlap substantially with the green points for all three DM masses considered. This signals that the ACT data can be accommodated in this framework in consonance with the DM observables.

The ACT-compatible points in the $m_H-|\sin\theta|$ plane (see \cite{Robens2026ExtendedScalarSectors} for a recent review) do not show much variation with change in DM mass. Larger values of $m_H$ are accompanied
by progressively smaller allowed scalar mixing, whereas larger mixing
is concentrated toward the lower-mass part of the displayed region. It is observed that a combination of ACT data and LHC exclusion rules out $m_H \lesssim$ 400 GeV in all the three cases.

Taken together, Figs.~1--3 illustrate the correlated nature of the
constraints in this framework. The ACT-compatible inflationary
parameters are mapped, through RG evolution, onto the low-energy
$B-L$ sector; the relic-density requirement then singles out the
$Z_{BL}$ resonance, and direct-detection, LEP, LHC, and Higgs-sector
constraints further restrict the surviving points. Thus, the viable
regions in the two planes are projections of a common set of parameter
points satisfying the cosmological and particle-physics requirements
simultaneously. In particular, the resonance condition explains the
benchmark-dependent displacement in the left panels, while the
collider and scalar-sector restrictions account for the bounded
mixing-mass region in the right panels.

\section{Post-inflationary reheating}

The condition $\hat{\epsilon} = 1$ marks the end of inflation after which the inflaton begins to oscillate around its minimum \cite{Kofman1994Reheating,Kofman1997TheoryReheating,Allahverdi2010Reheating}. The oscillations can potentially be in two phases, i.e., an $\omega_\phi = \frac{1}{3}$ (radiation-like) phase as well as an $\omega_\phi = 0$ (matter-like) phase \cite{Turner1983CoherentOscillations}, where $\omega_\phi$ refers to the equation of state parameter of the inflaton. In order to understand the two phases distinctly, we first look at the following sequence of epochs in a post-inflationary cosmological setup:
\be
\text{Inflation end} \Rightarrow \omega_\phi = \frac{1}{3}~\text{phase} \Rightarrow \omega_\phi = 0~\text{phase} \Rightarrow \text{Reheating completion} \Rightarrow \text{horizon re-entry} \nonumber
\ee
Denoting the horizon exit comoving mode as $k$, one can write $k = a_* H_*$, where $a_*$ and $H_*$ respectively are the FLRW scale factor and Hubble expansion rate at that epoch. It subsequently follows
\be
\ln\Big(\frac{k}{a_* H_*} \Big) = \ln\Big(\frac{a_{\text{end}}}{a_*}\frac{a_{\phi,\text{mat}}}{a_{\text{end}}}
\frac{a_{\text{RH}}}{a_{\phi,\text{mat}}}\frac{a_{k,\text{late}}}{a_{\text{RH}}} \frac{k}{a_{k,\text{late}}H_*} \Big) = 0. \label{e:chain1}
\ee
In Eqn.(\ref{e:chain1}), $a_{\text{end}}$ and $a_{\phi,\text{mat}}$ respectively refer to the scale factors at the onset of $\omega_\phi = 1/3$ and $\omega_\phi = 0$ inflaton oscillations. In that sense, $a_{\text{end}}$ ($a_{\phi,\text{mat}}$) marks the beginning of the radiation-like (matter-like) phase of the inflaton. During its oscillation phase, the inflaton decays to other particles thereby reheating and creating the thermal bath. The reheating phase concludes at $a_{\text{RH}}$ during which the inflaton energy density becomes equal to the radiation energy density. The scale factor when the $k$ = 0.05 Mpc$^{-1}$ mode re-enters the horizon is $a_{k,\text{late}} \simeq 4.38 \times 10^{-5}$. 

During cosmological evolution, the number of e-folds from epoch $a_1$ to $a_2$ ($a_2 > a_1$) is defined as $\ln\big( \frac{a_2}{a_1} \big)$. The number of inflationary e-folds is therefore $N_e = \frac{a_{\text{end}}}{a_*}$. The energy densities at the various aforesaid epochs are denoted by $\rho_{\text{end}},\rho_{\phi,\text{mat}},\rho_{\text{RH}}$ and $\rho_{k,\text{late}}$. At $a_{\phi,\text{mat}}$, the quadratic part of the potential becomes non-negligible. One thus writes
\besub
\bea
\rho_{\text{end}} = \frac{4}{3}V_{\phi_{\text{end}}} &\simeq& \frac{1}{3}\l_S(\phi_{\text{end}})\phi_{\text{end}}^4 = \frac{4}{9\xi_S^2}\l_S(\phi_{\text{end}}) M^4_P, \label{e:rad} \\
\rho_{\phi,\text{mat}} &\simeq& \l_S(v_{BL}) v_{BL}^2. \label{e:mat}
\eea
\eesub
The quartic coupling $\l_S$ is taken at two different scales in Eqns.(\ref{e:rad}) and (\ref{e:mat}) as relevant to the corresponding epochs. Next, the energy densities at the completion of reheating and at horizon ren-entry are given by
\besub
\bea
\rho_{\text{RH}} &=& \frac{\pi^2}{30}g_*(T_{\text{RH}})T^4_{\text{RH}}, \\
\rho_{k,\text{late}} &=& \frac{\pi^2}{30}g_*(T_{k,\text{late}})T^4_{k,\text{late}}. 
\eea
\eesub
In the above, $T_{\text{RH}}$ is the reheating temperature obtainable from the $\rho_{\phi} = \rho_{\text{rad}}$ condition. With an inflaton decay width $\Gamma_\phi$, a useful estimate of the reheating temperature is $T_{\text{RH}} \simeq \frac{1.73}{(g_*(T_{\text{RH}}))^{1/4}}\sqrt{\Gamma_\phi M_P}$. The horizon re-entry temperature $T_{k,\text{late}}$ can be extracted from the entropy-conservation principle $a_{k,\text{late}} T_{k,\text{late}} = a_0 T_0$. Using  $a_0 = 1,~T_0$ = 2.73 K, one obtains $T_{k,\text{late}} \simeq 5.37 \times 10^{-9}$ GeV. Further, $g_*(T_{\text{RH}})$ and $g_*(T_{k,\text{late}})$ are the number of relativistic degrees of freedom at the two temperatures. 

Using the redshift properties of the energy densities at various epochs, one can rewrite Eq.(\ref{e:chain1}) as
\be
N_e = -\Bigg\{\frac{1}{4}\ln \left( \frac{\rho_{\text{end}}}{\rho_{\phi,\text{mat}}} \right) + \frac{1}{3}\ln \left( \frac{\rho_{\phi,\text{mat}}}{\rho_{\text{RH}}}\right) + \frac{1}{4}\ln \left( \frac{\rho_{\text{RH}}}{\rho_{k,\text{late}}}\right) + \ln \left( \frac{k}{a_{k,\text{late}}H_*} \right)\Bigg\}. \label{e:Ne1}
\ee
Equation (\ref{e:Ne1}) directly relates $N_e$ to the various post-inflationary stages. It remains valid as long as $\rho_{\text{end}} > \rho_{\phi,\text{mat}} > \rho_{\text{RH}} > \rho_{k,\text{late}}$, i.e., the number of e-folds associated with each transition is positive. However, $T_{\text{RH}}$ can be appropriately high for a large inflaton decay width. And this may lead to an opposite hierarchy $\rho_{\text{RH}} > \rho_{\phi,\text{mat}} $. This may imply a complete transfer of energy from inflaton to radiation even
before the onset of $\omega_\phi = 0$ state during the inflaton oscillations. In that case, a direct transition is signalled from inflaton domination with $\omega_\phi = 1/3$ to standard radiation domination thereby skipping the $\omega_\phi=0$ phase altogether. Therefore, the cosmological sequence gets modified to
\be
\text{Inflation end} \Rightarrow \omega_\phi = \frac{1}{3}~\text{phase}  \Rightarrow \text{Reheating completion} \Rightarrow \text{horizon re-entry} \nonumber
\ee
Eq.(\ref{e:Ne1}) accordingly changes to
\bea
N_e &=& -\Bigg\{\frac{1}{4}\ln \left( \frac{\rho_{\text{end}}}{\rho_{\text{RH}}} \right) + \frac{1}{4}\ln \left( \frac{\rho_{\text{RH}}}{\rho_{k,\text{late}}}\right) + \ln \left( \frac{k}{a_{k,\text{late}}H_*} \right)\Bigg\}, \nonumber \\
\text{that is,}~N_e &=& -\Bigg\{\frac{1}{4}\ln \left( \frac{\rho_{\text{end}}}{\rho_{k,\text{late}}} \right) + \ln \left( \frac{k}{a_{k,\text{late}}H_*} \right)\Bigg\}. \label{e:Ne2}
\eea
We demonstrate determining $N_e$ from Eqns.(\ref{e:Ne1}) and (\ref{e:Ne2}) through some suitable benchmark points in the ensuing subsections. 

\subsection{Case I: $\rho_{\phi,\text{mat}} > \rho_{\text{RH}}$} The inflaton decay width must be appropriately low to predict such an hierarchy among energy densities, as explained before. The inflaton mass is given by $m_\phi \simeq 2 \l_S v_{BL}$\footnote{References \cite{Borah2021MinimalBLInflation} and \cite{Enckell2018RunningNonminimalInflation} also discuss post-inflationary reheating in $U(1)_{B-L}$ models for different inflationary dynamics.}. In the case where $m_{\phi} < 2m_{N_\alpha},2m_{Z_{BL}}$ and the inflaton decay starts at temperature $T \gg v$, the electroweak symmetry is still unbroken and therefore an inflaton-Higgs mixing is absent. Consequently, the $\phi \to \text{SM}~\text{SM}$ decays also remain absent since they are turned on through mixing only. In that case, it is therefore useful to consider the decay channels $\phi \to Z_{BL} f_1 \bar{f_2}$ and $\phi \to f_1 \bar{f_1} f_2 \bar{f_2}$ with $f_1,f_2$ denoting the SM fermions that are massless at this stage. Here, such three-body and four-body decay channels respectively involve one and two off-shell $Z_{BL}$ and have non-zero widths even for a vanishing inflaton-Higgs mixing. We put forth the following benchmark points in Table \ref{t:BPA} to test this.
 \begin{table}[htbp]
  \centering
  \label{tab:benchmark_points}
  \begin{tabular}{|c|c|c|c|c|c|c|c|c|c|}\hline
    BP & $m_H$ & $\sin\theta$ & $m_{Z_{BL}}$ & $g_{BL}$  & $m_{N_1}$ & $m_{N_2}$ & $m_{N_3}$ & $\Omega h^2$ & 
    $\sigma_{\text{SI}}$ \\ \hline \hline
    BP1A & 0.615 TeV    & 0.087    & 10.907 TeV & 0.223 & 5 TeV & 1.776 TeV & 0.549 TeV & d & e  \\ \hline
    BP2A & 1.107 TeV    & 0.075   & 21.400 TeV & 0.207 & 10 TeV & 15.638 TeV & 14.625 TeV & d & e   \\ \hline
  \end{tabular}
  \caption{Benchmark points corresponding to low $\Gamma_\phi$}
  \label{t:BPA} 
\end{table}
These benchmarks are consistent with the theoretical and exclusion constraints discussed before. They predict relic density values within the Planck 2$\sigma$ band and this can be understood from the fact that they 
lie in the vicinity of the resonance funnel $2m_{N_1} \simeq m_{Z_{BL}}$. In addition, the benchmarks also respect the latest LZ-bound on DM direct detection. Given the particle masses, we infer that $\phi$ dominantly decays to the four-body final state with $\Gamma_\phi \simeq abcd$. The inflaton widths are in the $\mathcal{O}(10^{-14}~\text{GeV})$ ballpark for these two benchmarks. The reheating temperatures are consequently $\mathcal{O}(100~\text{GeV})$. Table \ref{t:BPA_infl} displays values of $\Gamma_\phi$ and $T_{\text{RH}}$ for BP1A and BP2A.

With this, we determine the evolution of inflaton and radiation energy densities by solving the following Boltzmann equations \cite{Giudice2001LargestTemperature,Allahverdi2010Reheating}.
\besub
\bea
\frac{d \rho_\phi}{dt} + 3 H(1+\omega_\phi)\rho_\phi &=& -\Gamma_\phi \rho_\phi, \\
\frac{d \rho_R}{dt} + 4 H \rho_R &=& \Gamma_\phi \rho_\phi.
\eea
\eesub
\begin{figure}[htpb!]
\begin{center}
{\centering
\includegraphics[height = 6 cm, width = 6.5 cm]{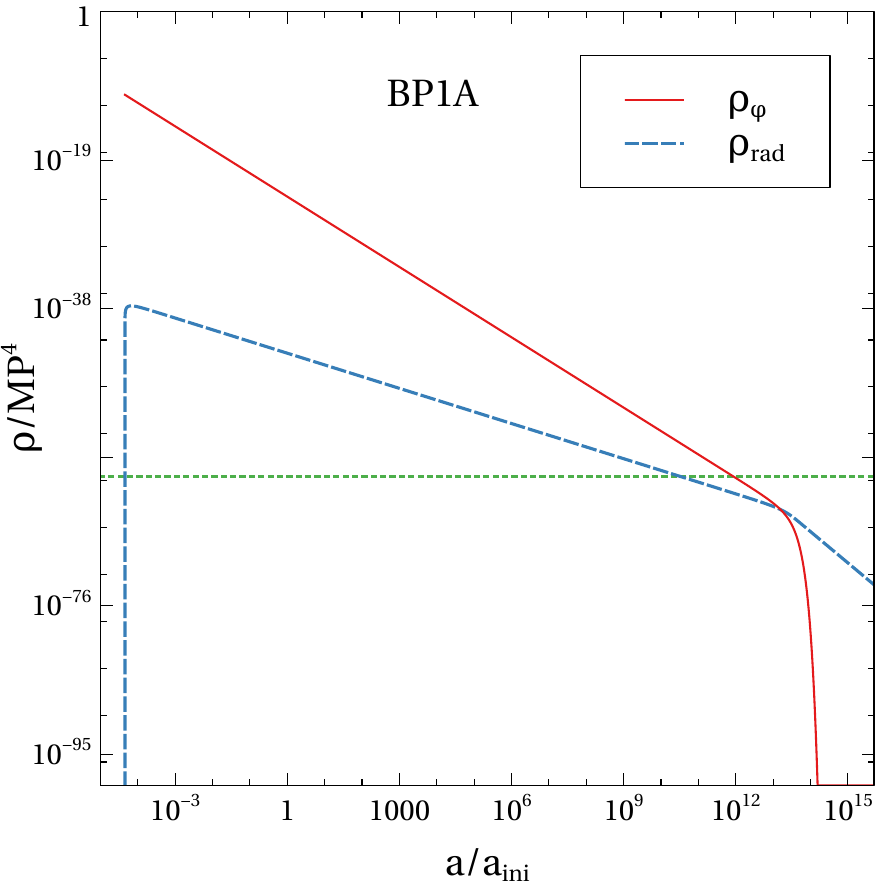}~~
\includegraphics[height = 6 cm, width = 6.5 cm]{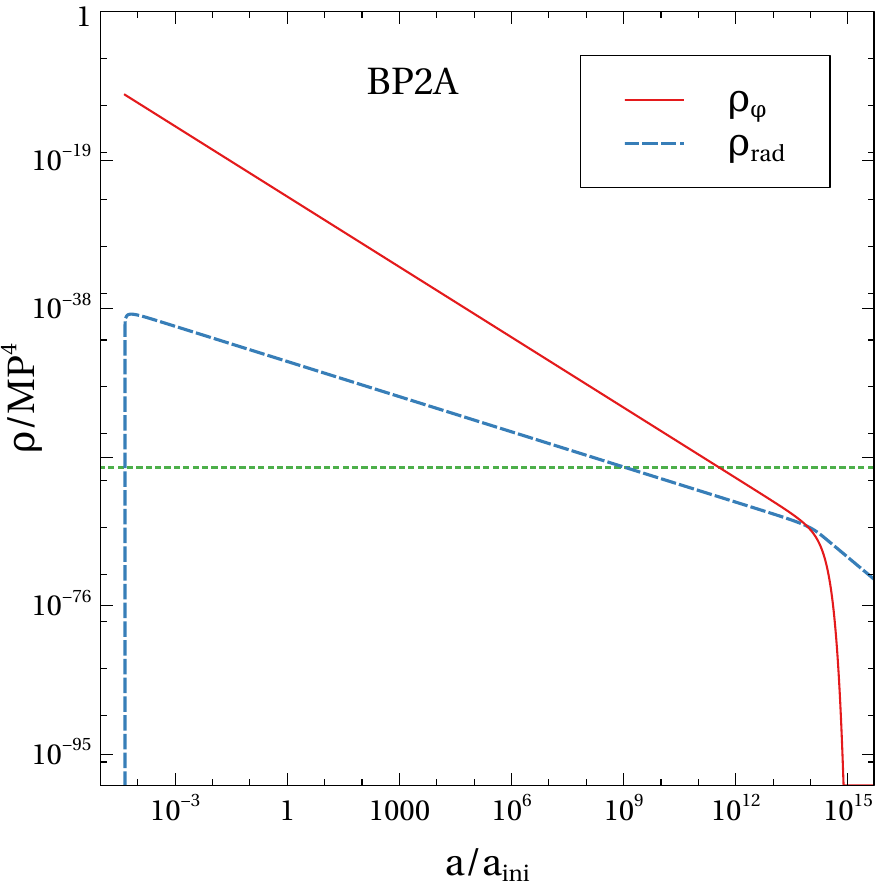}}
\caption{Evolution of the inflaton and radiation energy densities for BP1A and BP2A. The color-coding is mentioned in the legends. The horizontal line corresponds to $\rho_{\phi,\text{mat}}$.}
\label{f:BPA}
\end{center}
\end{figure} 
Here, $\rho_R$ is the radiation energy density and $H = \sqrt{\frac{\rho_\phi + \rho_R}{3 M^2_P}}$ is the Hubble rate. The initial conditions taken are 
$\rho_\phi(t_0) = \frac{4}{3}V(\phi_{\text{end}})$ and $\rho_R(t_0) \simeq 0$.
Since $\rho_{\phi,\text{mat}}$ is fixed for a given parameter point, we take $\omega_\phi = 1/3$ for $\rho_\phi > \rho_{\phi,\text{mat}}$ and $\omega_\phi = 0$ for $\rho_\phi < \rho_{\phi,\text{mat}}$ during the evolution. The evolution trajectories corresponding to the BPs in Table \ref{t:BPA} are shown in Fig.\ref{f:BPA}. It is seen in Fig.\ref{f:BPA} that $\rho_\phi$ crosses the $\rho_{\phi,\text{mat}}$ line earlier compared to when it becomes equal to $\rho_R$ for all the BPs. This confirms the presence of the matter-like phase of the inflaton. The reheating temperature is determined from $\rho_\phi = \rho_R$.

\begin{figure}[htpb!]
\begin{center}
{\centering
\includegraphics[height = 6 cm, width = 6.5 cm]{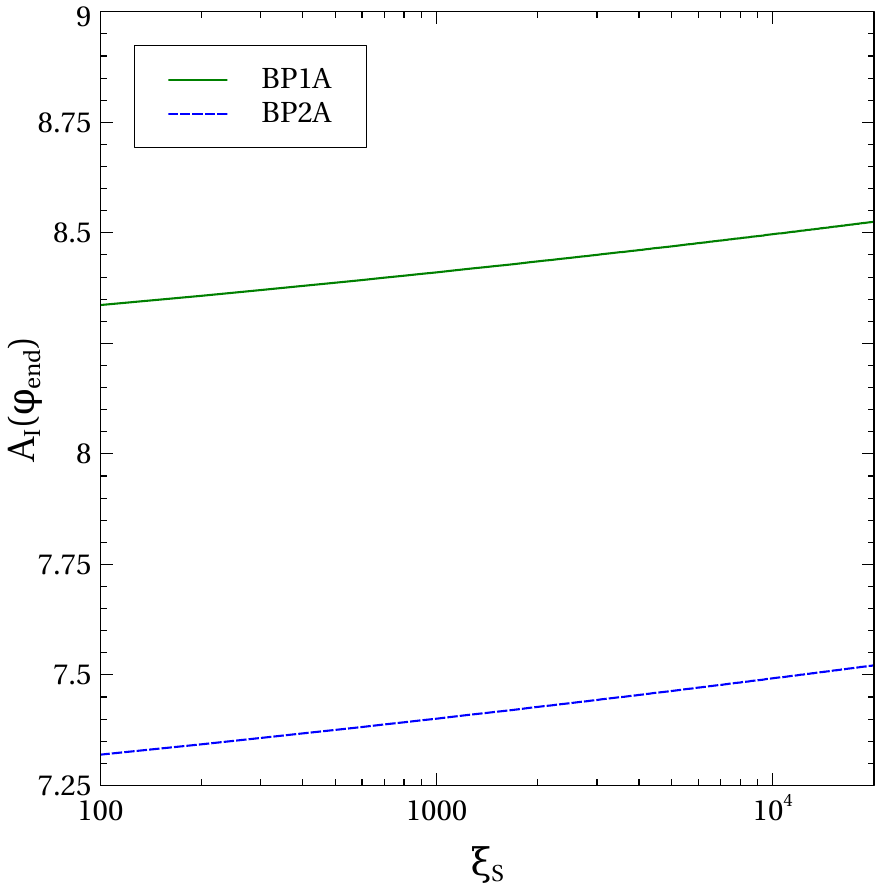}~~~
\includegraphics[height = 6 cm, width = 6.5 cm]{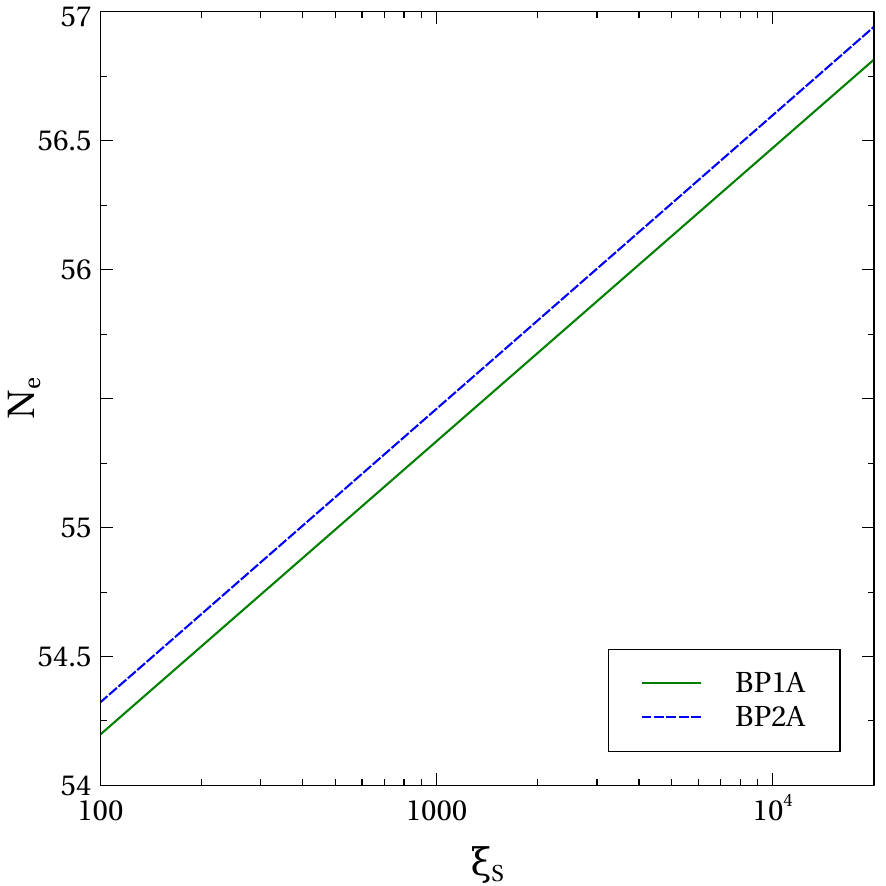}}
\caption{Variation of $A_I(\phi_{\text{end}})$ (left) and $N_e$ with $\xi_S$ (right) for BP1A and BP2A. The color coding is explained in the legends.}
\label{f:ziS_light}
\end{center}
\end{figure}

During horizon-exit, we obtain from Eqns.(\ref{e:r}) and (\ref{e:As})
\be
H_* = \pi M_P \sqrt{\frac{r A_s}{2}} = \sqrt{\frac{\l_S(\phi_{\text{end}})}{12}}\frac{M_P}{\pi \xi_S}.
\ee
Therefore, the right hand side of Eqn.(\ref{e:Ne1}) has a dependence on 
$\xi_S$. More elaborately, there is a direct dependence through 
$\rho_{\text{end}}$ and $H_*$ and a more implicit RG-driven dependence through $\l_S(\phi_{\text{end}})$ and $A_I(\phi_{\text{end}})$ since 
$\phi_{\text{end}} = \Big(\frac{4}{3}\Big)^{1/4}\frac{M_P}{\sqrt{\xi_S}}$. Since the value of $\xi_S$ is a priori not known, we first study the variation of $A_I(\phi_{\text{end}})$ with $\xi_S$ in the left panel of Fig.\ref{f:ziS_light} for BP1A and BP2A. We find that the variation stays within $\lesssim 10\%$ for both benchmarks for $100 \leq \xi_S \leq 2 \times 10^4$. Using this, $N_e$ is computed as a function of $\xi_S$ and its variation shown in the right panel of Fig.\ref{f:ziS_light}. The number of inflationary e-folds lies in the interval $N_e\in[54,57]$ over this range of $\xi_S$.

 \begin{table}[htbp]
  \centering
  \label{tab:benchmark_points}
  \begin{tabular}{|c|c|c|c|c|c|c||}\hline
    BP & $\Gamma_\phi$ & $T_{\text{RH}}$ & $N_e$ & $\xi_S$  & $n_s$ & $r$  \\ \hline \hline
    BP1A & $7.20 \times 10^{-14}$ GeV & $1.45 \times 10^2$ GeV & 54.96 & $4.97 \times 10^2$ & 0.9748 & $9.71 \times 10^{-3}$ \\ \hline
    BP2A & $4.83 \times 10^{-14}$ GeV & $1.18 \times 10^2$ GeV & 55.06 & $4.46 \times 10^3$ & 0.9735 & $8.63 \times 10^{-3}$ \\ \hline
  \end{tabular}
  \caption{Inflationary parameters for BP1A and BP2A}
  \label{t:BPA_infl} 
\end{table}

In order to predict $(N_e,\xi_S)$ more precisely, we numerically solve Eqns.(\ref{e:Ne1}) and (\ref{e:As}) simultaneously. The obtained values are subsequently used to compute $n_s$ and $r$ through Eqns. (\ref{e:ns}) and (\ref{e:r}). The results for BP1A and BP2A are given in Table \ref{t:BPA_infl}. The $n_s$ values are compatible with the ACT data at $1\sigma$. Furthermore, the measured value of $A_s$ constrains the number of inflationary e-folds to approximately 55, with the non-minimal coupling lying in the $\mathcal{O}(10^2)$ range.

\subsection{Case II: $\rho_{\phi,\text{mat}} < \rho_{\text{RH}}$}
We list benchmarks BP1B and BP2B in Table \ref{t:BPB} that feature the same 
$(m_{N_1},m_{Z_{BL}},g_{BL})$ values as BP1A and BP2A respectively. Since the DM phenomenology is primarily dictated by these parameters, relic density and direct detection cross sections remain the same as the earlier benchmarks.
\begin{table}[htbp]
  \centering
  \label{tab:benchmark_points}
  \begin{tabular}{|c|c|c|c|c|c|c|c|c|c|}\hline
    BP & $m_H$ & $\sin\theta$ & $m_{Z_{BL}}$ & $g_{BL}$  & $m_{N_1}$ & $m_{N_2}$ & $m_{N_3}$ & $\Omega h^2$ & 
    $\sigma_{\text{SI}}$ \\ \hline \hline
    BP1B & 2.892 TeV    & 0.038    & 10.907 TeV & 0.223 & 5 TeV & 1.333 TeV & 9.520 TeV & d & e  \\ \hline
    BP2B & 5.294 TeV    & 0.013   & 21.400 TeV & 0.207 & 10 TeV & 26.783 TeV & 2.033 TeV & d & e   \\ \hline
  \end{tabular}
  \caption{Benchmark points corresponding to high $\Gamma_\phi$}
  \label{t:BPB} 
\end{table}
However, the inflaton masses are higher and thus $\phi \to N_2 N_2~(N_3 N_3)$ kinematically opens for BP1B (BP2B). The inflaton decay widths are up to $\mathcal{O}(10^{-2}~\text{GeV})$ and thus the reheating temperatures are 
$\mathcal{O}(10^7~\text{GeV})$ (Table~\ref{t:BPB_infl}). 

\begin{figure}[htpb!]
\begin{center}
{\centering
\includegraphics[height = 6 cm, width = 6.5 cm]{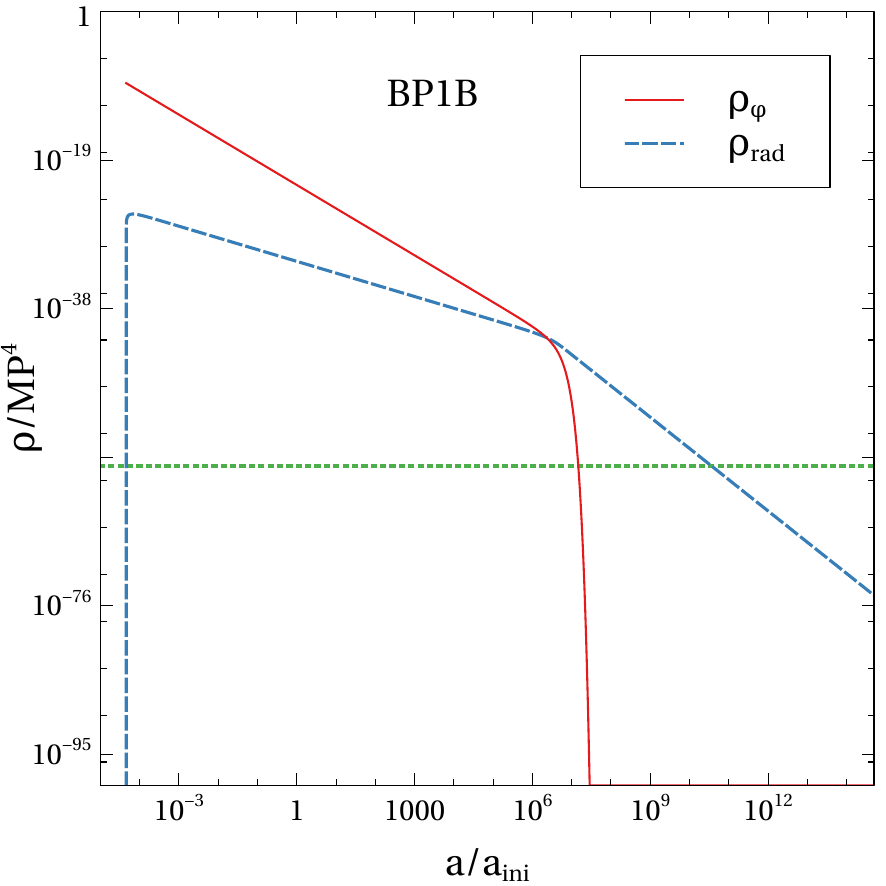}~~
\includegraphics[height = 6 cm, width = 6.5 cm]{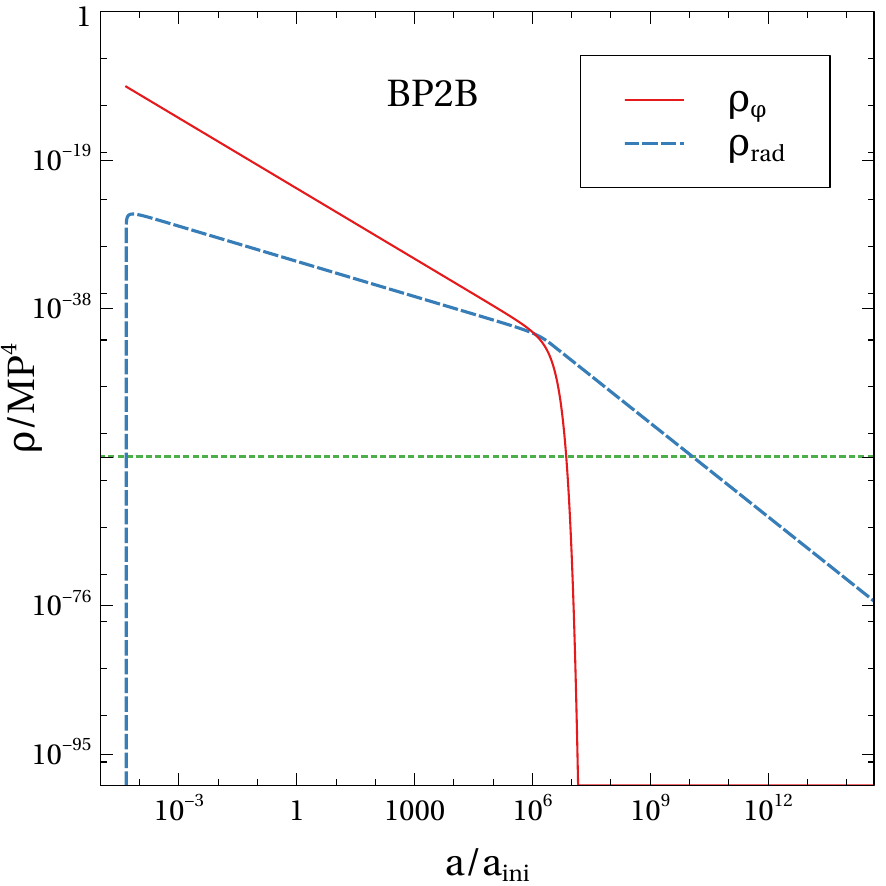}}
\caption{Evolution of the inflaton and radiation energy densities for BP1B and BP2B. The color-coding is mentioned in the legends. The horizontal line corresponds to $\rho_{\phi,\text{mat}}$.}
\label{f:BPB}
\end{center}
\end{figure}

A direct consequence of the larger inflaton decay widths is that reheating is completed before the matter-like phase begins. This is corroborated by Fig.\ref{f:BPB} where the $\rho_\phi$ curves meet the respective $\rho_R$ curves prior to touching the horizontal lines corresponding to 
$\rho_{\phi,\text{mat}}$.

\begin{figure}[htpb!]
\begin{center}
{\centering
\includegraphics[height = 6 cm, width = 6.5 cm]{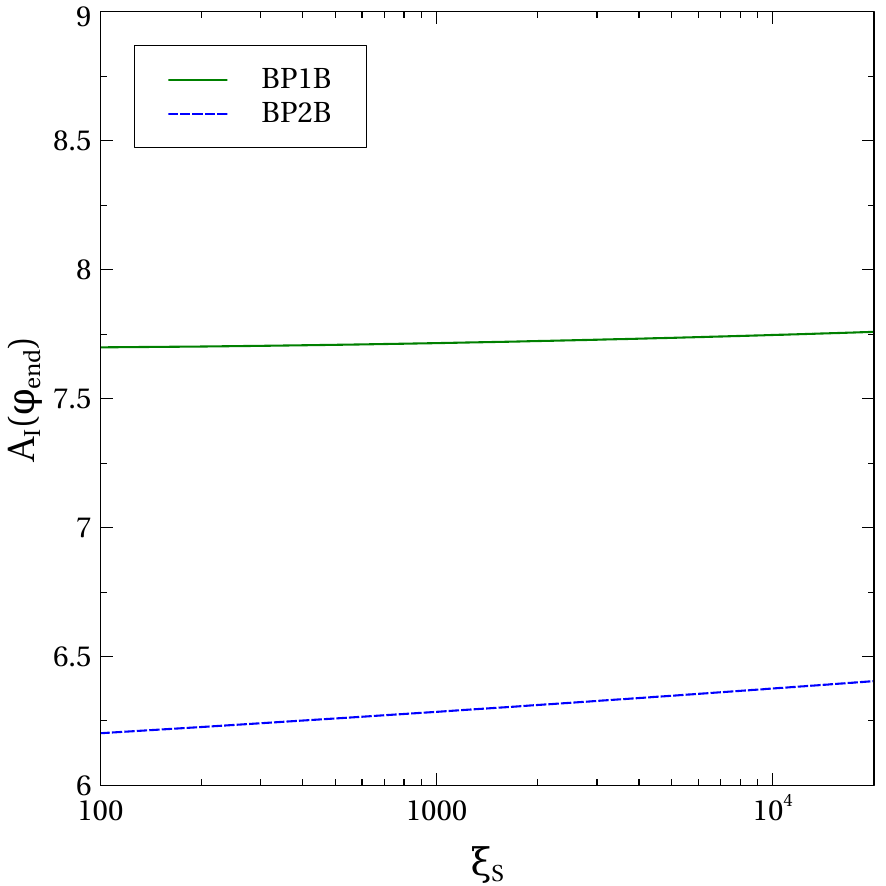}~~~
\includegraphics[height = 6 cm, width = 6.5 cm]{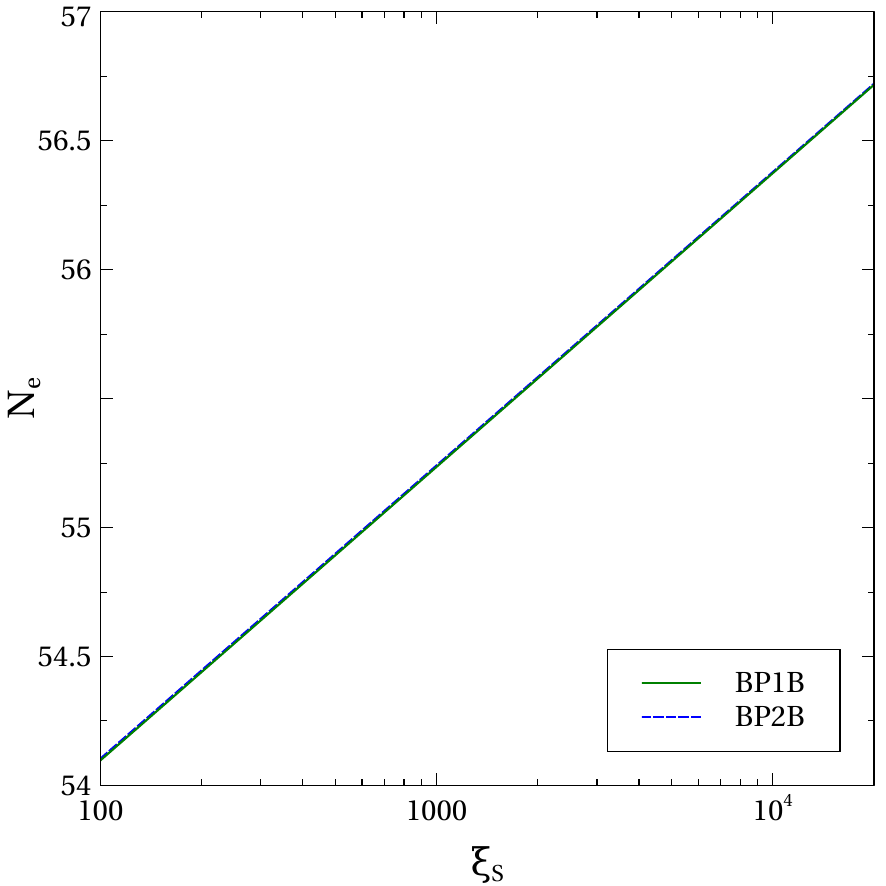}}
\caption{
Variation of $A_I(\phi_{\text{end}})$ (left) and $N_e$ with $\xi_S$ (right) for BP1B and BP2B. The color coding is explained in the legends.}
\label{f:BPB_infl}
\end{center}
\end{figure} 

The variation of $A_I(\phi_{\text{end}})$ and $N_e$ for BP1B and BP2B is displayed in Fig.\ref{f:BPB_infl}. We find that $A_I(\phi_{\text{end}})$ varies mildly while $N_e$ stays in a similar range as the earlier benchmarks. 
Enforcing the measurement of $A_s$ tantamounts to solving Eqns.(\ref{e:Ne2}) and (\ref{e:As}) simultaneously. We subsequently find that $N_e$ is slightly higher, around $\simeq 55.6$ while $\xi_S \sim \mathcal{O}(10^3)$.

 \begin{table}[htbp]
  \centering
  \label{tab:benchmark_points}
  \begin{tabular}{|c|c|c|c|c|c|c||}\hline
    BP & $\Gamma_\phi$ & $T_{\text{RH}}$ & $N_e$ & $\xi_S$  & $n_s$ & $r$  \\ \hline \hline
    BP1B & $4.924 \times 10^{-3}$ GeV & $3.79 \times 10^7$ GeV & 55.67 & $2.453 \times 10^3$ & 0.9745 & $8.96 \times 10^{-3}$ \\ \hline
    BP2B & $2.140 \times 10^{-2}$ GeV & $7.90 \times 10^7$ GeV & 55.64 & $2.266 \times 10^3$ & 0.9728 & $7.77 \times 10^{-3}$ \\ \hline
  \end{tabular}
  \caption{Inflationary parameters for BP1B and BP2B}
  \label{t:BPB_infl} 
\end{table}

\section{Conclusions}

The minimal $U(1)_{B-L}$ model is one of the simplest extensions of the SM gauge sector that predicts non-zero neutrino masses through the RHNs it features. It can also accommodate a DM candidate if the lightest RHN is stabilised using an additional $\mathbb{Z}_2$ symmetry. In this work, 
we have investigated radiatively corrected inflation in the minimal
$U(1)_{B-L}$ model, with particular focus on its compatibility
with the recent ACT data on the spectral index and the subsequent post-inflationary dynamics. The scalar
responsible for $B-L$ symmetry breaking is taken to be the
inflaton in this study. A non-minimal coupling of this scalar with gravity is also introduced. We have found that the quantum corrections that determine the shape of the inflationary potential are determined by the same gauge, scalar and
Yukawa interactions that control the phenomenology of the model at
lower energies. This provides a direct link between the CMB observables
and the model parameter space.

We have explored this connection by
evolving the couplings from the $B-L$ breaking to the inflationary
scale $\phi_{\text{end}}$ using one-loop RG equations. The inflationary observables are evaluated
using the RG-evolved couplings at $\phi_{\rm end}$, with the
end of inflation determined through the slow-roll condition. Since it is not possible to pinpoint the number of inflationary e-folds $N_e$ and the non-minimal coupling $\xi_S$ using ACT data alone, we have scanned over them at this level. Demanding that the spectral index $n_s$ satisfies the ACT measurement at $2\sigma$ constrains the model parameter space. We have projected the allowed parameter points in the $g_{BL}-m_{Z_{BL}}$ and $|\sin\theta|-m_H$ planes. It is subsequently seen that the ACT-compatible regions can indeed survive various direct search constraints coming from particle colliders like LEP and LHC. Additionally, the same regions are also consistent with the observed DM relic density and direct detection rates within the latest LZ bound. This specifically happens because the $2m_{N_1}\simeq m_{Z_{BL}}$ resonance condition necessary for obtaining $\Omega h^2 \sim 0.1$ lies in the ACT-allowed parameter regions for the chosen values of the DM mass. In addition, this cosmological constraint is also seen to rule out $m_H \lesssim 400$ GeV while also specifically correlating the same with $|\sin\theta|$.

We have then studied the post-inflationary evolution by solving the coupled
Boltzmann equations for the inflaton and radiation energy densities.
An important aspect here is the possibility of two
distinct stages in the oscillatory evolution of the inflaton: an
initial radiation-like phase, followed by a matter-like phase once the
quadratic contribution to its potential becomes relevant. Depending
on the inflaton decay width, reheating can be completed either after
or before the onset of the latter phase. We have explicitly
demonstrated both possibilities through two sets of benchmark points.
For the first set, the inflaton decays via $\phi \to 4f$ leading to
$\mathcal{O}(10^{-14}~\mathrm{GeV})$ widths. In contrast, the second set
features substantially larger decay widths owing to kinematically open $\phi \to N_2 N_2,N_3 N_3$ modes thereby predicting
$\Gamma_\phi\sim\mathcal{O}(10^{-3}-10^{-2}~\mathrm{GeV})$. We have then solved for $N_e$ and $\xi_S$  using the measurement of the power spectrum $A_s$. We have found that $N_e$ remains 
$\simeq 55$ for the chosen benchmarks and the corresponding values of the scalar-to-tensor ratio is in the $7 \times 10^{-3} \lesssim r \lesssim 10^{-2}$ range. Overall, the minimal $U(1)_{B-L}$ model emerges as a successful framework to satisfy the ACT data on $n_s$ consistently with the low energy observables. It also stipulates $r$ to lie in a narrow window that can be probed using future CMB polarization experiments like CORE \cite{Bouchet2011COrE}, AliCPT \cite{Li2019AliCMB}, LiteBIRD \cite{Matsumura2014LiteBIRD}, and CMB-S4 \cite{Abazajian2019CMBS4}.

\section{Acknowledgement} NC would like to acknowledge Visva-Bharati for support. Declaration of AI use: GPT=5.2 was used in language polishing. The analytical and numerical work was carried out by the authors themselves who take full responsibility for the scientific content.

\section{Appendix}

\subsection{The coefficient $A$ for the minimal $U(1)_{B-L}$}
The Coleman-Weinberg correction to the tree-level potential is given by
\bea
V_{\text{CW}}(\phi) &=& \frac{1}{64 \pi^2} \sum_{i} \left[ n_i  M^4_i(\phi) \bigg(\ln\Big(\frac{M^2_i(\phi)}{\mu^2}\Big) - \frac{3}{2}\bigg)\right], \label{e:cw}
\eea
where the sum runs over all the fields interacting to $\phi$. Further, $n_i$ and $M_i(\phi)$ denote the degrees of freedom and field-dependent mass of the $i$th field. One then obtains the following for the minimal $U(1)_{B-L}$.
\besub
\bea
M_{h_0}^2(\phi)=M_{G^\pm}^2(\phi) = M_{G_0}^2(\phi) = \frac{1}{2}\l_{HS}\phi^2, \\
M_{s_0}^2(\phi) = 3\lambda_S\phi^2,~M_{a_0}^2(\phi) = \lambda_S\phi^2, \\
M_{Z_{BL}}^2(\phi)
= 4g_{BL}^2\phi^2,~
M_{N_\alpha}^2(\phi)
=2y_\alpha^2\phi^2.
\eea
\eesub
The various degrees of freedom are
\be
n_{s_0} = n_{a_0} = 1,~n_{Z_{BL}} = 3,~n_\alpha = -2.
\ee
Plugging the above into Eqn.(\ref{e:cw}) and collecting the coefficient of the $\frac{1}{64\pi^2} \phi^4 \ln\Big( \frac{\phi}{\mu} \Big)$ term leads to
Eqn.(\ref{e:A}).

\subsection{Relation between $N_e$ and the horizon-exit scale $\phi_{\text{ini}}$}

The Jordan frame action in Eqn.(\ref{e:SJ}) for $G(\phi) \simeq 1$ is
\begin{equation}
S=\int d^4x\,\sqrt{-g}\left[
U(\phi)R-\frac{1}{2}g^{\mu\nu}\partial_\mu\phi\,\partial_\nu\phi
-V(\phi)\right].
\end{equation}
Varying the above with respect to $\phi$ and $g_{\mu\nu}$ lead to
\besub
\bea
U'(\phi)R+\frac{1}{a^3}\partial^\mu
\left(a^3\partial_\mu\phi\right)-V'(\phi)&=&0, \label{e:phi_var} \\
U G_{\mu\nu}
+(\Box U)g_{\mu\nu}
-\nabla_\mu\nabla_\nu U
- \left[-\frac{1}{2}\partial_\rho\phi\,\partial^\rho\phi
-V(\phi)\right]
&=& 0. \label{e:g_var}
\eea
\eesub 

For the flat FLRW metric ansatz:
\begin{equation}
ds^2=-dt^2+a^2(t)\left[dr^2+r^2d\Omega^2\right],
\end{equation}
Eqn.(\ref{e:phi_var}) becomes
\begin{equation}
\ddot{\phi}+3\frac{\dot a}{a}\dot{\phi}
-6\left(\frac{\ddot a}{a}+\frac{\dot a^2}{a^2}\right)
U'(\phi)+V'(\phi)=0. \label{e:e1}
\end{equation}

On the other hand, using $(\mu,\nu)=(0,0),~(i,j)$ in Eqn.(\ref{e:g_var}) give
\besub
\bea
\frac{1}{2}\dot{\phi}^{\,2}-V(\phi)
+6\left[\frac{\dot a^2}{a^2}U(\phi)
+\frac{\dot a}{a}U'(\phi)\dot{\phi}\right] &=& 0, \label{e:e2} \\
\ddot{\phi}+2\frac{\dot a}{a}\dot{\phi}
+\frac{U''(\phi)}{U'(\phi)}\dot{\phi}^{\,2}
+2\left(\frac{\ddot a}{a}+\frac{\dot a^2}{a^2}\right)
\frac{U(\phi)}{U'(\phi)}
+\frac{\frac{1}{2}\dot{\phi}^{\,2}-V(\phi)}
{2U'(\phi)} &=& 0. \label{e:e3}
\eea
\eesub
Using Eqns.(\ref{e:e1})-(\ref{e:e3}) and defining the Hubble parameter $H = \frac{\dot{a}}{a}$, one obtains
\besub
\bea
\ddot{\phi}+3\frac{\dot a}{a}\dot{\phi}-F(\phi) = 0, \\
H^2 = \frac{V(\phi)}{6U(\phi)}
-\frac{U'(\phi)}{3U(\phi)}F(\phi).
\eea
\eesub
where the function $F(\phi)$ is 
\begin{equation}
F(\phi)\simeq
\frac{2U(\phi)V'(\phi)-U'(\phi)V(\phi)}
{U(\phi)+3[U'(\phi)]^2}.
\end{equation}

The functional forms of $U(\phi)$ and $V(\phi)$ in this work and the $A \ll 64 \pi^2,~\xi_S >> 1$ limits lead to
\besub
\bea
F(\phi) &=&
-\frac{\lambda\phi^3\left[
M_P^2(A+64\pi^2)+A_I\phi^2\xi_S
+4A_I M_P^2\ln\!\left(\frac{\phi}{\phi_{\rm end}}\right)
\right]}
{64\pi^2\left[M_P^2+\xi_S\phi^2(1+6\xi_S)\right]}, \\
&\simeq&
-\frac{\lambda M_P^2}{6\xi_S^2}\,
\phi\left(1+\frac{\phi^2}{\phi_I^2}\right).
\eea
\eesub
One similarly obtains for the Hubble parameter,
\begin{equation}
H^2(\phi)\simeq
\frac{\lambda_S\phi^4}{12\xi_S}
+\frac{\lambda_S M_P^2}{3\xi_S^2}
\left(1+\frac{\phi^2}{\phi_I^2}\right).
\end{equation}

Neglecting the $\ddot{\phi}$ term during slow-roll,
\begin{equation}
3H\dot{\phi}-F(\phi)\simeq0,
\qquad
\dot{\phi}\simeq\frac{F(\phi)}{3H(\phi)}. \label{e:phidot}
\end{equation}

Using Eqn.(\ref{e:phidot}) into the definition of the number inflationary of e-folds leads to
\begin{align}
N_e
&=\int_{t_{\rm ini}}^{t_{\rm end}}H\,dt
=\int_{\phi_{\rm ini}}^{\phi_{\rm end}}
\frac{H}{\dot{\phi}}\,d\phi
=3\int_{\phi_{\rm ini}}^{\phi_{\rm end}}
\frac{H^2}{F}\,d\phi.
\end{align}

Substituting the various functions above and using $\xi_S \gg 1$ gives
\begin{align}
N_e={}&
\int_{\phi_{\rm ini}}^{\phi_{\rm end}}
\left\{
\frac{
\displaystyle \frac{3\lambda_S\phi^2}{12\xi_S}
+\frac{\lambda_S M_P^2}{\xi_S^2}
\left(1+\frac{\phi^2}{\phi_I^2}\right)}
{\displaystyle
-\frac{\lambda_S M_P^2}{6\xi_S^2}\,
\phi\left(1+\frac{\phi^2}{\phi_I^2}\right)}
\right\}d\phi
\\[1ex]
\simeq{}&
-\frac{3\xi_S}{2M_P^2}
\int_{\phi_{\rm ini}}^{\phi_{\rm end}}
\frac{\phi}{(1+\phi^2/\phi_I^2)}\,d\phi
\\[1ex]
={}&
-\frac{3\xi_S\phi_I^2}{4M_P^2}
\ln\!\left[
\frac{1+\phi_{\rm end}^2/\phi_I^2}
{1+\phi_{\rm ini}^2/\phi_I^2}
\right].
\end{align}

Finally, $A_I \ll 64 \pi^2$ implies $\phi_{\rm end} \ll \phi_I$. Therefore
\begin{equation}
N_e\simeq
\frac{48\pi^2}{A_I}
\ln\!\left(1+\frac{\phi_{\rm ini}^2}{\phi_I^2}\right).
\end{equation}

\subsection{One-loop beta functions}
The non-minimal coupling $\xi_H$ does not enter directly into the present analysis. Nevertheless, it is retained for consistency in the RG equations.
\besub
\bea
16\pi^2\beta_{\lambda_H}
&=& 24\lambda_H^2
+\frac{1}{2}\left(1+f^2\right)\lambda_{HS}^2
+\frac{3}{8}g_1^4
+\frac{9}{8}g_2^4
+\frac{3}{4}g_1^2g_2^2 \nonumber \\
&&
-3\lambda_Hg_1^2
-9\lambda_Hg_2^2
+12\lambda_H y_t^2
-6y_t^4, \\
16\pi^2\beta_{\lambda_S}&=& (18+2f^2)\lambda_S^2
+2\lambda_{HS}^2
+96g_{BL}^4 \nonumber\\
&&
-48\lambda_Sg_{BL}^2
+8\lambda_S\operatorname{Tr}(Y^\dagger Y)
-\operatorname{Tr}\!\left[(Y^\dagger Y)^2\right],\\
16\pi^2\beta_{\lambda_{HS}}
&=& 12\lambda_H\lambda_{HS}
+(6+2f^2)\lambda_S\lambda_{HS}
+4f^2\lambda_{HS}^2\nonumber\\
&&
-\frac{3}{2}\lambda_{HS}g_1^2
-\frac{9}{2}\lambda_{HS}g_2^2
-24\lambda_{HS}g_{BL}^2
+6\lambda_{HS}y_t^2
+4\lambda_{HS}\operatorname{Tr}(Y^\dagger Y),\\
16\pi^2\beta_{g_1}
&=&\frac{41}{6}g_1^3,
\\
16\pi^2\beta_{g_2}
&=&-\frac{19}{6}g_2^3,
\\
16\pi^2\beta_{g_3}
&=&-7g_3^3,
\\
16\pi^2\beta_{g_{BL}}
&=&\left(\frac{32}{3}+\frac{4}{3}f\right)g_{BL}^3,\\
16\pi^2\beta_{y_t}
&=&y_t\left(
\frac{9}{2}y_t^2
-\frac{17}{12}g_1^2
-\frac{9}{4}g_2^2
-8g_3^2
-\frac{2}{3}g_{BL}^2
\right), \\
16\pi^2\beta_{Y} &=& (1+f)\Big[2 Y Y^\dagger Y +  Y\text{Tr}(Y^\dagger Y)\Big] - 6 g^2_{BL} Y
\eea
\eesub

\bibliographystyle{JHEP}
\bibliography{rci_bl_ref} 
\end{document}